\pdfoutput=1
\documentclass[5p,times,twocolumn,nopreprintline]{elsarticle}

\usepackage[T1]{fontenc}
\usepackage[utf8]{inputenc}
\usepackage{amsmath,amssymb,amsthm}
\usepackage{graphicx}
\usepackage{booktabs}
\usepackage{microtype}
\usepackage{enumitem}
\usepackage[noend]{algpseudocode}
\usepackage[hidelinks]{hyperref}

\newtheorem{theorem}{Theorem}
\newtheorem{lemma}{Lemma}

\theoremstyle{definition}
\newtheorem{definition}{Definition}
\newtheorem{remark}{Remark}

\newcounter{algo}
\newenvironment{algobox}[2]{\par\smallskip\noindent\begin{minipage}{\linewidth}\small
\refstepcounter{algo}\label{#2}\hrule height 0.8pt\vspace{3pt}\noindent\textbf{Algorithm \thealgo.} #1\par
\vspace{3pt}\hrule\vspace{3pt}}{\vspace{3pt}\hrule\end{minipage}\par\smallskip}
\algrenewcommand\algorithmicindent{1.1em}

\newcommand{\Rp}{\mathbb{R}_{\ge 0}}
\newcommand{\N}{\mathbb{N}}
\newcommand{\K}{\mathbb{K}}
\newcommand{\hk}{\hat\kappa}
\newcommand{\he}{\hat\varepsilon}
\newcommand{\hd}{\hat\delta}
\newcommand{\ds}{d^{*}}
\newcommand{\es}{e^{*}}
\newcommand{\Desc}{\operatorname{Desc}}
\newcommand{\DescB}[2]{\operatorname{Desc}_{<#1}(#2)}
\newcommand{\out}{\operatorname{out}}
\newcommand{\head}{h}
\newcommand{\tails}{T}
\newcommand{\Relax}{\textsc{Relax}}
\newcommand{\FP}{\textsc{FindPivots}}
\newcommand{\BC}{\textsc{BaseCase}}
\newcommand{\BM}{\textsc{BMSSP}}
\newcommand{\D}{\mathcal{D}}
\newcommand{\Sc}{S^{\circ}}
\newcommand{\norm}[1]{\lVert #1\rVert}
\newcommand{\Pini}{P^{\mathrm{ini}}}
\newcommand{\Pc}{P^{\bullet}}
\newcommand{\Fbar}{\bar{\mathcal{F}}}

\begin{document}

\begin{frontmatter}

\title{Breaking the sorting barrier for shortest hyperpaths}

\author{Jyun-An Chen}
\author{Bing-Jyun Chung}
\author{Koying Chen}
\author{Po-Jui Chen}

\begin{abstract}
In a directed hypergraph, a hyperedge has one head and several tails, and it can be used only when all its tails have been derived.
With a non-negative weight on each hyperedge, the cost of a derivation is the sum of the weights of the hyperedges it applies.
Computing the cheapest derivation of every vertex from a source is the additive case of Knuth's grammar problem, and it contains the single-source shortest path problem.
Knuth showed that Dijkstra's algorithm extends to it, which gives time $O(\norm{H}+n\log n)$ for $n$ vertices and total size $\norm{H}$.
For directed graphs, Duan, Mao, Mao, Shu and Yin recently gave an algorithm that does not sort the vertices and is faster on sparse graphs, and Duan, Mao, Shu and Yin have since improved it.
We show that the method extends to hypergraphs.
We obtain a deterministic algorithm with running time $O(\norm{H}\sqrt{\log\norm{H}\,\log\log\norm{H}})$ for hypergraphs without isolated vertices.
The model is the comparison--addition model with unit-cost arithmetic on costs and on derivation-size counters.
This is the bound of the improved algorithm for sparse graphs, and it is faster than Knuth's algorithm when $\norm{H}=o\bigl(n\sqrt{\log n/\log\log n}\bigr)$.
The algorithm stays close to the original one, but the analysis has to change.
The original proofs follow the shortest-path tree, in which every vertex has one parent, whereas an optimal derivation gives a vertex several parents.
We rebuild the proofs around one observation: among the parents of a vertex, the one that is completed last sees all the others in their final state.
We also give a rule for breaking ties that works for derivation trees.
\end{abstract}

\begin{keyword}
shortest hyperpath \sep directed hypergraph \sep grammar problem \sep single-source shortest paths \sep comparison--addition model \sep sorting barrier
\end{keyword}

\end{frontmatter}

\section{Introduction}\label{sec:intro}

\begin{figure*}[t]
\centering
\includegraphics[width=0.82\textwidth]{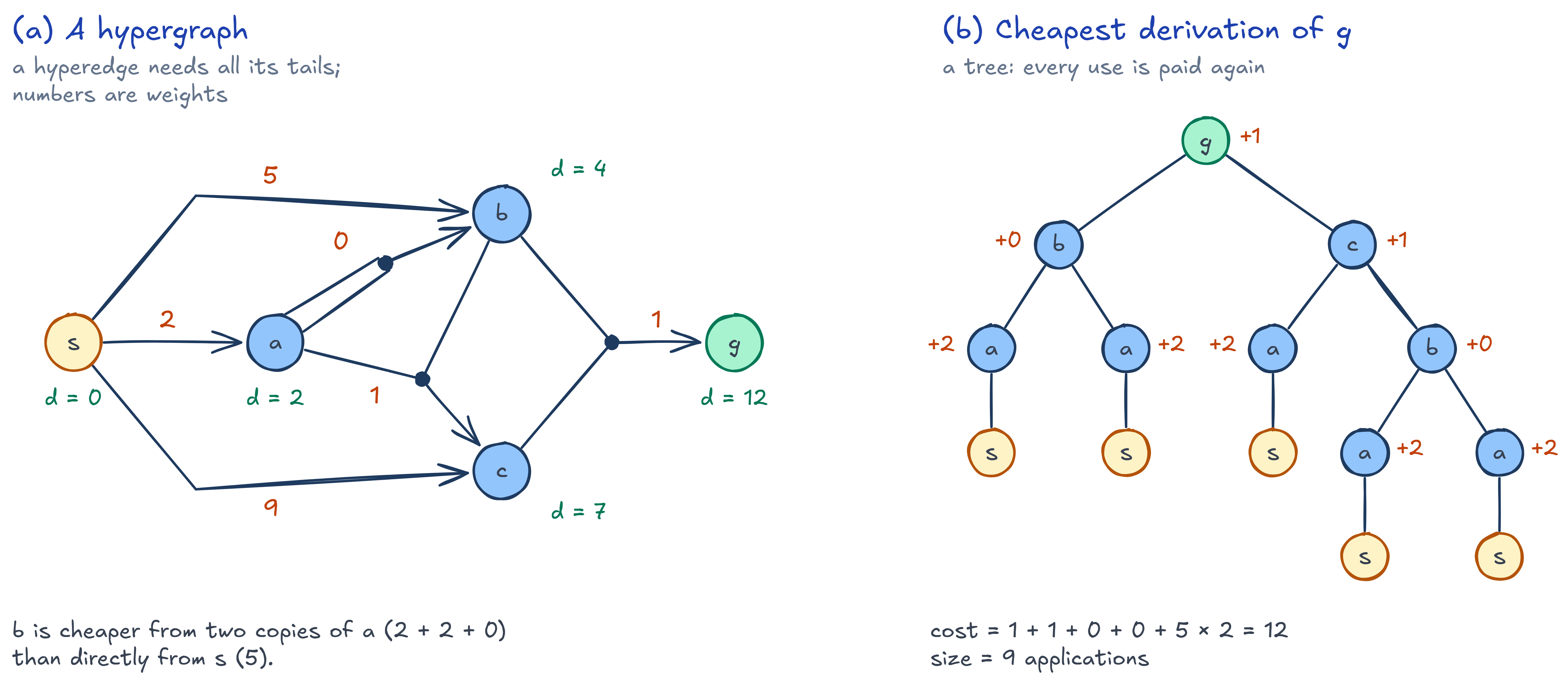}
\caption{A small instance. (a) A hyperedge has one head and one or two tails, and it can be applied when all its tails have been derived. Numbers on hyperedges are weights; $d$ is the optimal cost of each vertex. (b) The optimal derivation of $g$. Vertex $a$ is derived five times and paid five times. The derivation applies nine hyperedges, although only four different ones occur, and its cost is $12$.}
\label{fig:problem}
\end{figure*}

Suppose that items are produced by rules.
A rule names the items that must be at hand, the item it produces, and a cost.
A rule consumes its inputs, so an input that is needed twice has to be produced twice.
Starting from a raw material $s$, what is the cheapest way to produce each item (Figure~\ref{fig:problem})?

The same question appears under many names.
In a weighted grammar, a rule rewrites a nonterminal into other symbols and the cheapest parse is wanted~\cite{Knuth77,Nederhof03,KM04,Huang08}.
In a Datalog program over the tropical semiring, a fact is derived from other facts and the cheapest proof is wanted~\cite{RMS21}.
In an e-graph, a term is built from subterms and the cheapest term is extracted~\cite{SYL26}.
The common model is a \emph{directed hypergraph}~\cite{GLPN93,AL17}: a hyperedge $e$ has one head, a multiset of tails and a weight $w(e)\ge0$, and it can be applied once all its tails have been derived.
The cost $d(v)$ of a vertex $v$ is the smallest total weight of a derivation of $v$ from the source.
If every hyperedge has a single tail, this is the single-source shortest path problem.

Knuth~\cite{Knuth77} showed in 1977 that Dijkstra's algorithm~\cite{Dijkstra59} solves the problem, in fact for a wider class of cost functions.
With Fibonacci heaps~\cite{FT87} the running time is $O(\norm{H}+n\log n)$, where $n$ is the number of vertices and $\norm{H}$ the total size of the hyperedges.
Like Dijkstra's algorithm, it outputs the vertices in the order of their costs, so it sorts, and the term $n\log n$ cannot be avoided this way.

For ordinary directed graphs this \emph{sorting barrier} was broken only recently.
Duan, Mao, Mao, Shu and Yin~\cite{DMMSY25,DMMSY26J} gave a deterministic algorithm with running time $O(m\log^{2/3}n)$ in the comparison--addition model, which was later improved to $O(m\sqrt{\log n}+\sqrt{mn\log n\log\log n})$~\cite{DMSY26}.
Their method does not sort.
It works on a set of \emph{frontier} vertices, shrinks the frontier to a few \emph{pivots}, and recurses on ranges of distances.
We ask whether the method needs paths, or whether it also works for derivations.

\begin{figure*}[t]
\centering
\includegraphics[width=0.82\textwidth]{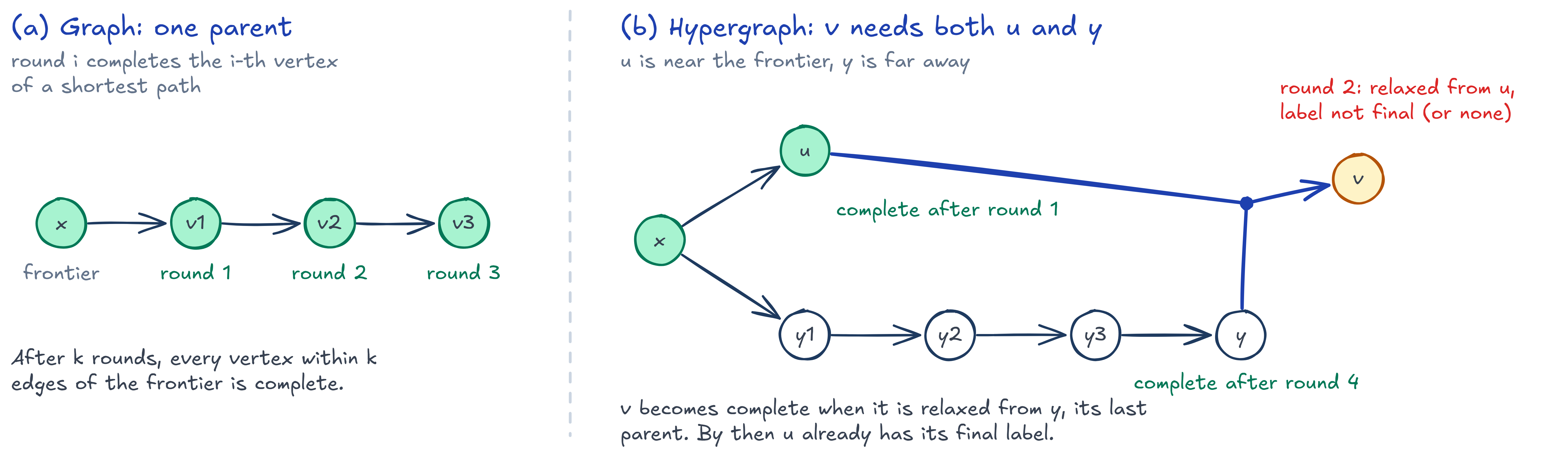}
\caption{Why the argument for graphs does not carry over. (a) In a graph every vertex has one parent, and round $i$ completes the $i$-th vertex of a shortest path. (b) In a hypergraph $v$ needs both $u$ and $y$. Round~2 relaxes the hyperedge from $u$, but while $y$ is incomplete this gives $v$ a label that is not final, or no label if $y$ has none. The relaxation that makes $v$ complete is the one started from $y$, the last parent of $v$; at that moment $u$ already has its final label.}
\label{fig:wait}
\end{figure*}

\paragraph{A small example}
Algorithms of this kind keep a \emph{label} for every vertex, the cost of the best derivation found so far.
\emph{Relaxing} a hyperedge tries to improve the label of its head from the labels of its tails, and a vertex is \emph{complete} once its label is optimal.
The analyses in~\cite{DMMSY25,DMSY26} are written in terms of the shortest-path tree, in which every vertex has one parent.
A key step of~\cite{DMMSY25} says: after $i$ rounds of relaxation from a complete frontier, every vertex whose shortest path has at most $i$ edges beyond the frontier is complete.
Figure~\ref{fig:wait} shows why this fails for hypergraphs.
A vertex $v$ with the optimal hyperedge $v\leftarrow(u,y)$ has two parents.
Suppose that $u$ is next to the frontier and $y$ is far from it.
Then $u$ is complete after the first round, and the second round relaxes the hyperedge from $u$.
This does not complete $v$: as long as the label of $y$ is not final, the label that $v$ receives is not final either, and if $y$ has no label yet, $v$ receives none.
So $v$ may have to wait arbitrarily long.
The faster algorithm of~\cite{DMSY26} replaces the rounds by local searches of Dijkstra type.
Its analysis uses the corresponding statement for a search that runs until nothing is left, and this statement fails for the same reason.
Optimal derivations form a directed acyclic graph and not a tree, and statements about the subtree below a vertex have no direct counterpart.

The same figure also shows the way out.
Whatever the order of events, one parent of $v$ is completed last; we call it the \emph{last parent} of $v$.
When $v$ is relaxed from its last parent, all other parents already have their final labels, so this relaxation gives $v$ its optimal label.
It is therefore enough to follow each vertex through its last parent.
All proofs in this paper are built on this observation.

\paragraph{Our results}
We show that the method does extend.

\begin{theorem}\label{thm:main}
Let $H$ be a directed hypergraph with non-negative real weights and a source $s$, with at least one hyperedge, in which every vertex other than $s$ occurs in a hyperedge.
The costs $d(v)$ of all vertices can be computed deterministically in time
\[
O\bigl(\norm{H}\sqrt{\log\norm{H}\,\log\log\norm{H}}\bigr)
\]
in the comparison--addition model with unit-cost arithmetic on costs and on derivation-size counters (Section~\ref{sec:model}).
\end{theorem}

A vertex that occurs in no hyperedge is trivial, and such vertices add a term $O(n)$ to the bound (Section~\ref{sec:defs}).
The theorem improves on the bound $O(\norm{H}+n\log n)$ of Knuth's algorithm when $\norm{H}=o\bigl(n\sqrt{\log n/\log\log n}\bigr)$.
The comparison is made in the model of the theorem, and the two algorithms do not use it in the same way.
Knuth's algorithm needs no size counters; they come from our rule for ties.
A counter can have a number of bits that is linear in the size of the input, and if counters were charged by their length, the gain would be lost on instances with large derivations (Remark~\ref{rem:model}).
To our knowledge it is the first algorithm for this problem that is faster than Knuth's on sparse instances in a comparison-based model.
The bound is the one of~\cite{DMSY26} for sparse graphs.
That paper has a refinement for denser graphs, which we do not carry over (Section~\ref{sec:concl}).

The algorithm follows~\cite{DMSY26} closely.
The contribution is the analysis, which differs in five places.
\begin{itemize}[nosep]
\item \emph{Dependencies.}
The shortest-path tree is replaced by a \emph{dependency DAG}, which we define from the execution of the algorithm itself: the parents of $v$ are the tails of the hyperedge that first gave $v$ its optimal value (Section~\ref{sec:dag}).
\item \emph{Pivots.}
In~\cite{DMSY26} the pivots are found by a bounded search from every frontier vertex, and the proof uses that a search which stops because nothing is left has completed everything below its root.
For hyperpaths this is false, because a vertex below the root can wait for a parent that belongs to another search.
We prove the statement that does hold, through the last parent: every vertex below the bound is completed by such a search or lies below a pivot (Lemma~\ref{lem:fp}).
\item \emph{The recursion.}
A recursive call returns a data structure with the vertices from which its caller must continue.
We describe it by one property: every unfinished vertex below the bound has an ancestor that is stored with its true key.
The invariants of the main loop are proved from this property, again through the last recursive call that returns a parent (Lemma~\ref{lem:bmssp}).
\item \emph{Counting.}
The three counting arguments of the time analysis are restated for incidences instead of edges (Lemmas~\ref{lem:once}, \ref{lem:q} and~\ref{lem:resel}).
The value of a hyperedge can still change after one of its tails is complete, and the proofs only use that it does not increase.
\item \emph{Ties.}
In~\cite{DMMSY25} equal path lengths are separated by comparing paths as sequences, which has no counterpart for derivation trees.
We compare pairs of a cost and a number of hyperedge applications, and accept an equal value only through the hyperedge that set the current label (Section~\ref{sec:ties}).
\end{itemize}

As for~\cite{DMMSY25,DMSY26}, the result is of theoretical interest: the gain over Knuth's algorithm is a factor of at most $\sqrt{\log n/\log\log n}$, on sparse instances only.
The result rests on the proofs; as a sanity check we also ran the algorithm and tested the invariants of the proofs on random instances, and nothing failed (Section~\ref{sec:sim}).

\paragraph{Organization}
Section~\ref{sec:related} reviews related work.
Section~\ref{sec:prelim} gives the definitions, the model, a normal form, and the tools for ties and dependencies.
Section~\ref{sec:alg} states the algorithm.
Sections~\ref{sec:correct} and~\ref{sec:time} prove its correctness and its running time.
Section~\ref{sec:sim} reports a sanity check by simulation, and Section~\ref{sec:concl} lists limitations and open problems.

\section{Related work}\label{sec:related}

\paragraph{Shortest paths and the sorting barrier}
Dijkstra's algorithm with Fibonacci heaps runs in time $O(m+n\log n)$~\cite{Dijkstra59,FT87}.
It is optimal among algorithms that output the vertices in sorted order, and in a stronger sense it is even universally optimal for this task~\cite{HHRTT24}.
For undirected graphs faster algorithms have been known for some time: linear time for integer weights on a word RAM~\cite{Thorup99}, a hierarchy-based algorithm for real weights~\cite{PR05}, and a randomized $O(m\sqrt{\log n\log\log n})$ algorithm in the comparison--addition model~\cite{DMSY23}.
For directed graphs with real weights, Duan et al.~\cite{DMMSY25} were the first to beat Dijkstra's bound on sparse graphs.
The bound was improved in~\cite{DMSY26}; this is the algorithm that we extend.
Several recent preprints sharpen lower-order factors or treat the undirected case~\cite{GZ26,HS26,Cai26,KR26}, and an implementation is studied in~\cite{CCF25}.
All of this work is about paths.
We are not aware of an extension to hyperpaths, and we do not improve any bound for graphs.

\paragraph{Hyperpaths and the grammar problem}
Knuth~\cite{Knuth77} generalized Dijkstra's algorithm to context-free grammars whose rules carry \emph{superior} functions.
Such a function is monotone and at least as large as each of its arguments; the sum of the arguments plus a non-negative constant is the main example.
Gallo, Longo, Pallottino and Nguyen~\cite{GLPN93} developed the theory of directed hypergraphs and their hyperpaths and gave algorithms of this type; see~\cite{AL17} for a survey.
Whether a vertex can be derived at all can be decided in linear time~\cite{DG84}.
Ramalingam and Reps~\cite{RR96} maintain the solution of the grammar problem under changes of the input, and Nielsen, Andersen and Pretolani~\cite{NAP05} compute the $K$ best hyperpaths.
All these algorithms extract vertices in sorted order and thus need time $\Omega(n\log n)$ in a comparison model.

\paragraph{Applications}
Parsing with weighted grammars can be phrased as a shortest hyperpath problem~\cite{KM04,Huang08}, and Knuth's algorithm is the basis of best-first parsers~\cite{Nederhof03,FM07}.
Provenance of Datalog queries over ordered semirings is computed in the same way~\cite{RMS21}, and so is the extraction of a cheapest term from an e-graph when costs add up over the term tree~\cite{SYL26}.
In these applications the hypergraphs are large and sparse, which is the regime of Theorem~\ref{thm:main}, although we make no claim of practical speed.

\section{Preliminaries}\label{sec:prelim}

This section fixes the problem and prepares three tools.
A normal form bounds the degrees (Section~\ref{sec:normal}).
Extended costs make every comparison strict (Section~\ref{sec:ties}).
The dependency DAG takes the place of the shortest-path tree (Section~\ref{sec:dag}).
Table~\ref{tab:notation} collects the notation.

\begin{table}[t]
\centering
\caption{Notation.}
\label{tab:notation}
\small
\begin{tabular}{@{}lp{0.66\columnwidth}@{}}
\toprule
Symbol & Meaning\\
\midrule
$d(v)$ & optimal cost of $v$\\
$\ds(v)$ & optimal extended cost of $v$, a pair (cost, size)\\
$\delta(v)$ & true key of $v$, the pair $\langle\ds(v),v\rangle$\\
$\hk[v]$, $\hd[v]$ & current label and current key of $v$\\
$\he[v]$ & hyperedge that set the current label of $v$\\
complete & $\hk[v]=\ds(v)\neq\infty$\\
$\es(v)$ & hyperedge that first gave $v$ its optimal label\\
parents of $v$ & tails of $\es(v)$\\
$\Desc(A)$ & descendants of $A$ in the dependency DAG, including $A$\\
$\DescB{B}{A}$ & vertices of $\Desc(A)$ with true key below $B$\\
$\Sc$ & vertices of $S$ that are complete at the time of the call\\
exact in $\D$ & complete and stored in $\D$ with its true key\\
$t$, $k$, $L$ & parameters: $t\approx\sqrt{\log n\log\log n}$, $k=\lceil t/\log t\rceil$, $L=\lceil(\log n)/t\rceil$\\
$\sigma_l$, $\theta_l$, $M_l$ & size limits of a call at level $l$ (Section~\ref{sec:par})\\
\bottomrule
\end{tabular}
\end{table}

\subsection{Hypergraphs, derivations and costs}\label{sec:defs}

A \emph{directed hypergraph} $H=(V,E)$ consists of a finite set $V$ of vertices and a finite set $E$ of hyperedges.
Each hyperedge $e$ has a \emph{head} $\head(e)\in V$, a non-empty finite multiset $\tails(e)$ of \emph{tails} from $V$, and a weight $w(e)\in\Rp$.
We write $n=|V|$ and $\norm{H}=\sum_{e\in E}(1+|\tails(e)|)$.
For $u\in V$, $\out(u)$ is the set of hyperedges that have $u$ among their tails.
A pair $(e,u)$ with $u\in\tails(e)$ is an \emph{incidence}; a tail that occurs twice in $e$ gives one incidence.
A source $s\in V$ is fixed.
We assume that $E\neq\emptyset$ and that every vertex other than $s$ occurs in at least one hyperedge, as its head or as a tail.
Then $n\le\norm{H}+1$ and $\norm{H}\ge2$.
A vertex that occurs in no hyperedge has cost $\infty$, or $0$ if it is $s$; without the assumption, such vertices add a term $O(n)$ to every running time in this paper.

A \emph{derivation} of $v\in V$ is a finite rooted tree whose nodes are labelled by vertices and whose root is labelled $v$.
Every node is either a leaf labelled $s$, or it is assigned a hyperedge $e$ whose head is the label of the node, and it has $|\tails(e)|$ children whose labels form the multiset $\tails(e)$.
Nodes of the second kind are \emph{internal}.
The \emph{cost} of a derivation is the sum of $w(e)$ over its internal nodes, and its \emph{size} is the number of internal nodes.
Let $d(v)$ be the infimum of the costs of the derivations of $v$, with $d(v)=\infty$ if there is none.
In Figure~\ref{fig:problem}(b) the derivation of $g$ has cost $12$ and size $9$.

A derivation is \emph{path-simple} if no two nodes on a root-to-leaf path carry the same label.
If two nodes on such a path carry the same label, we can replace the subtree at the upper node by the subtree at the lower one.
The result is a derivation of the same vertex whose cost is not larger and whose size is strictly smaller.
Hence the infimum is attained by a path-simple derivation, of which there are finitely many, and (see~\cite{Knuth77}) $d(s)=0$ and, for $v\ne s$,
\begin{equation}\label{eq:bellman}
d(v)=\min_{e:\,\head(e)=v}\Bigl(w(e)+\sum_{u\in \tails(e)} d(u)\Bigr),
\end{equation}
where the sum runs over the multiset $\tails(e)$ and the minimum of the empty set is $\infty$.

\subsection{Model of computation}\label{sec:model}

We use the comparison--addition model of~\cite{DMMSY25}.
Weights are subject only to additions and comparisons, each at unit cost, and everything else runs on a standard RAM with words of $O(\log\norm{H})$ bits.
In addition, every label carries a non-negative integer counter, the size of a derivation.
We assume that adding and comparing two counters takes unit time.
Counters stay below $2^{N}$, where $N$ is the number of vertices of the normal form defined below (Remark~\ref{rem:size}).

\begin{remark}\label{rem:model}
The assumption on counters is of the same kind as the one the model makes for costs.
With two tails per hyperedge, the optimal cost itself can be $2^{\Omega(n)}$ times the largest weight: take $v_i\leftarrow(v_{i-1},v_{i-1})$ with unit weights.
So for integer weights neither our algorithm nor Knuth's runs in the stated time on a word RAM; both bounds count arithmetic operations on numbers of this magnitude.
The counters are nevertheless an additional assumption, and it concerns only our algorithm: Knuth's algorithm has no counters.
If all weights in the example are zero, every cost is $0$, while the only derivation of $v_i$ has size $2^{i}-1$.
On such an instance Knuth's algorithm stays within its bound on a word RAM, and ours does so only because counters are charged at unit cost.
A tie-breaking rule that needs only $O(\log n)$-bit auxiliary values would remove the assumption, and we leave it open.
\end{remark}

\subsection{Normal form}\label{sec:normal}

\begin{figure}[t]
\centering
\includegraphics[width=0.98\columnwidth]{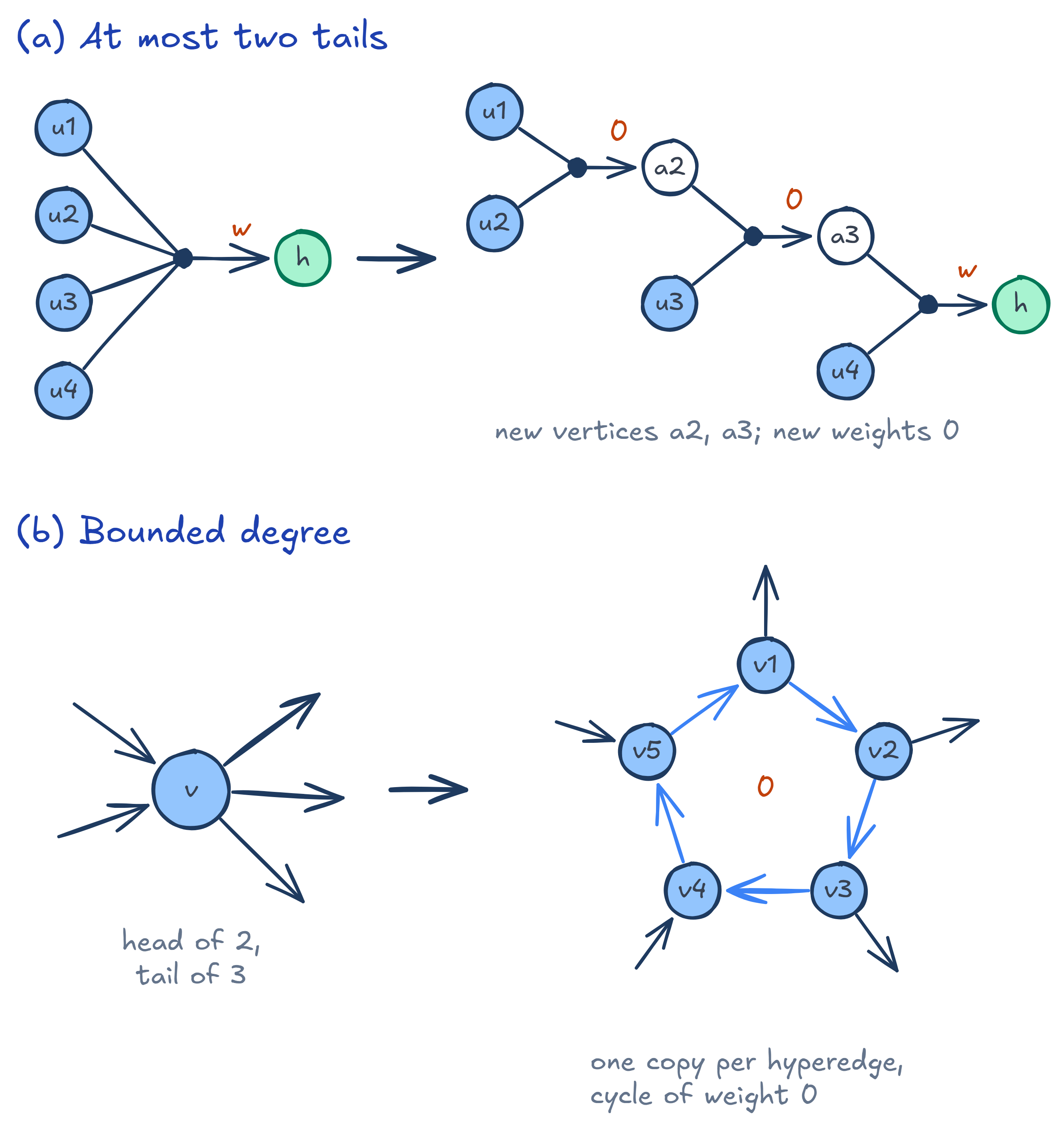}
\caption{The normal form. (a) A hyperedge with four tails becomes a chain of hyperedges with two tails; the new hyperedges have weight $0$. (b) A vertex that occurs in many hyperedges becomes a cycle of copies joined by hyperedges of weight $0$, one copy for each hyperedge.}
\label{fig:normal}
\end{figure}

As in~\cite{DMMSY25}, where vertices are replaced by cycles to obtain constant degree~\cite{Frederickson85}, we first simplify the input (Figure~\ref{fig:normal}).

\begin{lemma}\label{lem:normal}
Given $H$ and $s$, one can construct in time $O(n+\norm{H})$ a hypergraph $H'$ with a source $s'$ and a map $\varphi\colon V\to V'$ such that $d_{H'}(\varphi(v))=d_H(v)$ for all $v\in V$.
$H'$ has $O(n+\norm{H})$ vertices and hyperedges, every hyperedge of $H'$ has at most two tails, counted with multiplicity, and every vertex $x$ of $H'$ is the head of at most two hyperedges and satisfies $|\out(x)|\le 2$.
\end{lemma}

\begin{proof}
\emph{Step 1: two tails.}
Let $e$ be a hyperedge with tails $u_1,\dots,u_r$, $r\ge 3$.
Replace it by new vertices $a_2,\dots,a_{r-1}$ and the hyperedges $a_2\leftarrow(u_1,u_2)$ and $a_j\leftarrow(a_{j-1},u_j)$ for $3\le j\le r-1$, all of weight $0$, and $\head(e)\leftarrow(a_{r-1},u_r)$ of weight $w(e)$.
Each $a_j$ is the head of a single hyperedge, so a derivation of $a_j$ consists of derivations of $u_1,\dots,u_j$ joined by hyperedges of weight $0$.
Hence the derivations of an original vertex in the two hypergraphs correspond to each other with equal costs.
The size grows by a constant factor.

\emph{Step 2: bounded degree.}
Let $H_1$ be the result of Step 1.
For each vertex $v$ create one copy for each hyperedge with head $v$, one copy for each hyperedge in $\out(v)$, one extra copy if $v=s$, and one copy if there is none so far.
Join the copies of $v$ by hyperedges with one tail and weight $0$ that form a directed cycle; if there is one copy, add nothing.
Replace each hyperedge $e$ of $H_1$ by a hyperedge of the same weight whose head and tails are the copies created for $e$.
Let $s'$ be the extra copy of $s$, and let $\varphi(v)$ be any copy of $v$.
Each copy is the head of at most one cycle hyperedge and one other hyperedge, and it is a tail of at most one cycle hyperedge and one other hyperedge.

A derivation of $v$ in $H_1$ becomes a derivation of any copy of $v$ in $H'$ of the same cost when cycle hyperedges are inserted.
Conversely, take a derivation in $H'$ and contract every internal node that is assigned a cycle hyperedge; such a node has one child, which is a copy of the same vertex.
This gives a derivation in $H_1$ of the same cost.
So all copies of $v$ have cost $d_{H_1}(v)=d_H(v)$ in $H'$.
\end{proof}

From now on $H$ is in normal form and $n$ is its number of vertices.
Every hyperedge has at most two tails and $|\out(u)|\le2$ for all $u$, so there are at most $2n$ incidences.

\subsection{Ties: extended costs and keys}\label{sec:ties}

\begin{figure}[t]
\centering
\includegraphics[width=0.98\columnwidth]{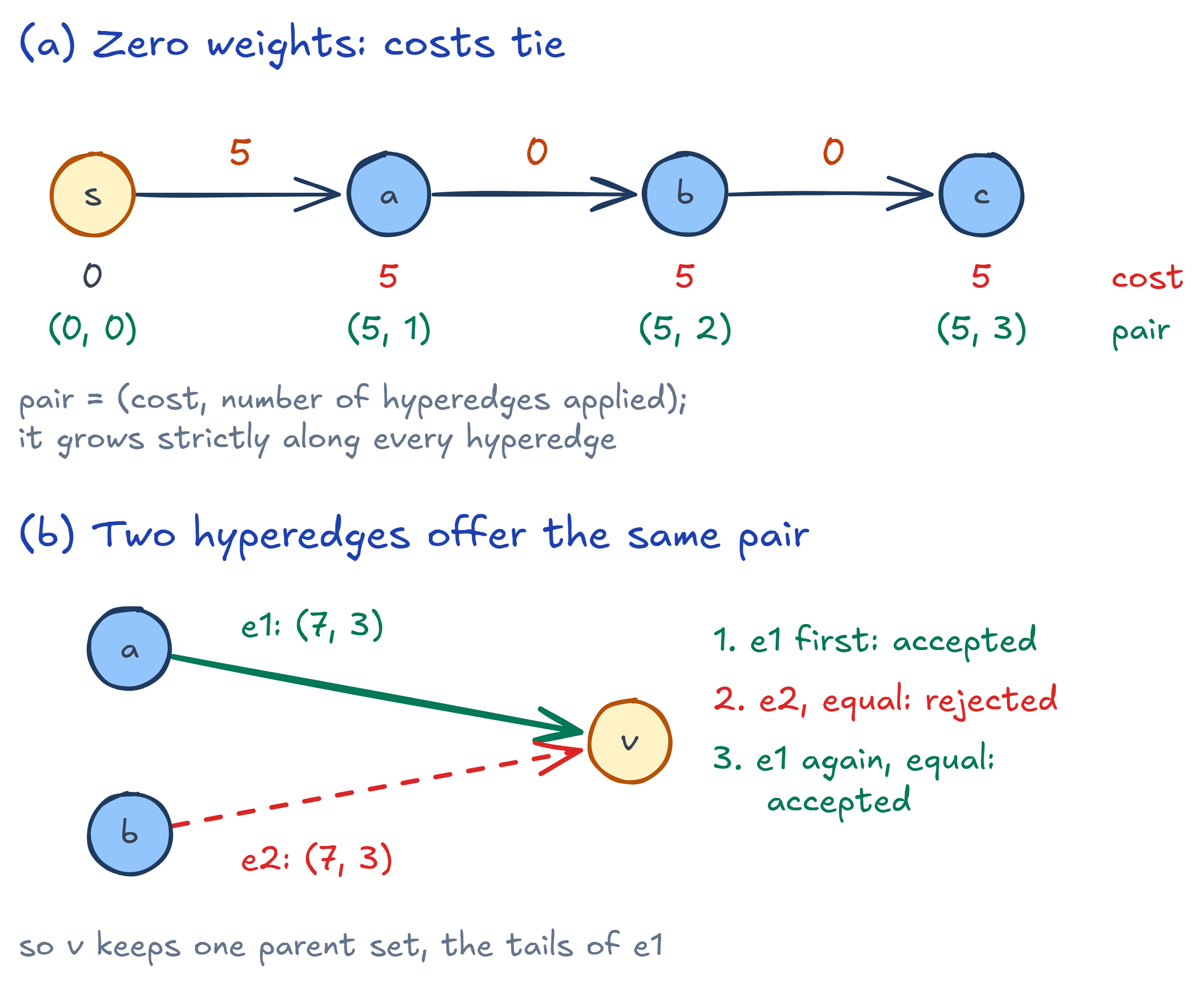}
\caption{Breaking ties. (a) With weights $0$, costs alone do not separate a vertex from the vertices it depends on. The pair (cost, size) grows strictly along every hyperedge. (b) Two hyperedges offer $v$ the same pair. The first one sets the label; an equal value is accepted later only if it comes through the same hyperedge.}
\label{fig:ties}
\end{figure}

The algorithm must compare values of different vertices, and the proofs need these comparisons to be strict along dependencies.
With zero weights or equal costs this fails (Figure~\ref{fig:ties}).
We therefore refine the costs.

Let $\K=\Rp\times\N$ with componentwise addition and the lexicographic order.
This order is total and compatible with addition:
\begin{equation}\label{eq:K}
a<b\ \Longrightarrow\ a+c<b+c\qquad(a,b,c\in\K).
\end{equation}
Put $\omega(e)=(w(e),1)$.
Then $\omega(e)>(0,0)$, so $a+\omega(e)>a$ for all $a\in\K$: with respect to $\omega$ every weight is strictly positive.
The \emph{extended cost} of a derivation is the sum of $\omega(e)$ over its internal nodes, that is, the pair of its cost and its size.
Let $\ds(v)\in\K\cup\{\infty\}$ be the smallest extended cost of a derivation of $v$.
By the argument for $d$ it exists, its first component is $d(v)$, and $\ds(s)=(0,0)$ and, for $v\ne s$,
\begin{equation}\label{eq:bellman2}
\ds(v)=\min_{e:\,\head(e)=v}\Bigl(\omega(e)+\sum_{u\in \tails(e)} \ds(u)\Bigr).
\end{equation}
Let $V_{\mathrm{fin}}=\{v:\ds(v)\ne\infty\}$.

To compare values of different vertices we fix a total order on $V$ and use \emph{keys}.
A key is an element of $\K\times V$, and keys are ordered lexicographically; in addition there is a largest key $\infty$.
The \emph{true key} of $v\in V_{\mathrm{fin}}$ is $\delta(v)=\langle \ds(v),v\rangle$, and $\delta(v)=\infty$ otherwise.
Finite keys of distinct vertices are distinct.
All bounds $B$, $B'$, $B_i$ below are keys.

\subsection{Labels and relaxation}

The algorithm maintains for every vertex $v$ a label $\hk[v]\in\K\cup\{\infty\}$ and a hyperedge $\he[v]$.
We use the conventions $a+\infty=\infty$ and $a<\infty$ for $a\in\K$; $\infty<\infty$ is false.
Initially $\hk[s]=(0,0)$, $\hk[v]=\infty$ for $v\ne s$, and $\he$ is undefined.
The \emph{current key} of $v$ is $\hd[v]=\langle\hk[v],v\rangle$, or $\infty$ if $\hk[v]=\infty$.
Labels change only through Algorithm~\ref{alg:relax}, which takes constant time.

\begin{algobox}{Relaxation of a hyperedge}{alg:relax}
\begin{algorithmic}[1]
\Function{Relax}{$e$}
  \State $val\gets\omega(e)+\sum_{u\in \tails(e)}\hk[u]$;\quad $h\gets\head(e)$
  \If{$val<\hk[h]$, or $val=\hk[h]\neq\infty$ and $\he[h]=e$}
     \State $\hk[h]\gets val$;\quad $\he[h]\gets e$
     \State \Return $\langle val,h\rangle$ \Comment{accepted}
  \EndIf
  \State \Return $\bot$ \Comment{rejected}
\EndFunction
\end{algorithmic}
\end{algobox}

The second condition in line~3 is the \emph{equality clause}.
An accepted call returns the new key of the head.

\begin{lemma}\label{lem:labels}
At all times the following holds.
\begin{enumerate}[label=\textup{(\alph*)},nosep]
\item $\hk[v]\ge \ds(v)$ for all $v$, labels never increase, and $\hk[s]=(0,0)$.
\item If a call $\Relax(e)$ is accepted with value $val=\ds(\head(e))$, then at that moment $\hk[u]=\ds(u)$ for every $u\in\tails(e)$.
\end{enumerate}
\end{lemma}

\begin{proof}
(a) We use induction on the number of accepted calls.
An accepted value is finite, so all labels in its sum are finite.
Every value is at least $\omega(e)>(0,0)=\hk[s]$, so no call with head $s$ is accepted.
For a head other than $s$, an accepted value is $\omega(e)+\sum_u\hk[u]\ge\omega(e)+\sum_u\ds(u)\ge\ds(\head(e))$ by~\eqref{eq:K} and~\eqref{eq:bellman2}.

(b) We have
$\ds(\head(e))\le\omega(e)+\sum_u\ds(u)\le\omega(e)+\sum_u\hk[u]=val=\ds(\head(e))$.
If $\hk[u]>\ds(u)$ for some $u$, the second inequality would be strict by~\eqref{eq:K}.
\end{proof}

Part (b) is where strict monotonicity of the sum is used.
A vertex $v$ is \emph{complete} at a given time if $\hk[v]=\ds(v)\neq\infty$.
By Lemma~\ref{lem:labels}(a) a complete vertex stays complete and its label does not change any more.
An accepted value also satisfies $val\ge\omega(e)+\hk[u]>\hk[u]$ for every tail $u$ of $e$.
We refer to this fact and to Lemma~\ref{lem:labels}(a) together as (L).

\subsection{The dependency DAG}\label{sec:dag}

The pseudocode leaves some orders open, for example the order in which a loop visits hyperedges.
We fix them arbitrarily, so that the algorithm is deterministic.
Its \emph{execution}, the sequence of calls of \Relax, is then determined by the input.
From the execution we define the object that replaces the shortest-path tree.
It is used only in the proofs; the algorithm never computes it.

\begin{definition}[Dependency DAG]\label{def:dag}
Let $v\in V_{\mathrm{fin}}\setminus\{s\}$.
If $v$ is complete at some time of the execution, let $\es(v)$ be the hyperedge of the first accepted call with head $v$ and value $\ds(v)$.
Otherwise let $\es(v)$ be any hyperedge that attains the minimum in~\eqref{eq:bellman2}.
The \emph{parents} of $v$ are the tails of $\es(v)$.
Let $\mathsf{D}$ be the directed graph on $V_{\mathrm{fin}}$ with an arc from each parent to its child.
For $A\subseteq V$, $\Desc(A)$ is the set of vertices reachable in $\mathsf{D}$ from $A\cap V_{\mathrm{fin}}$, including these.
For a key $B$, $\DescB{B}{A}=\{v\in\Desc(A):\delta(v)<B\}$.
\end{definition}

In both cases of the definition, $\ds(v)=\omega(\es(v))+\sum_{u\in\tails(\es(v))}\ds(u)$; in the first case this is Lemma~\ref{lem:labels}(b).
Note that $\mathsf{D}$ is defined from the whole execution.
A statement about $\mathsf{D}$ at some moment may refer to a hyperedge $\es(v)$ that is determined only later.
This is not circular, because the execution is one fixed sequence.

\begin{lemma}\label{lem:dag}
\begin{enumerate}[label=\textup{(D\arabic*)},leftmargin=*,nosep]
\item If $u$ is a parent of $v$, then $\ds(u)<\ds(v)$ and hence $\delta(u)<\delta(v)$.
So $\mathsf{D}$ is acyclic, every vertex of $V_{\mathrm{fin}}\setminus\{s\}$ has a parent, and $\Desc(\{s\})=V_{\mathrm{fin}}$.
\item If $v$ is complete at some time, so are all its ancestors in $\mathsf{D}$ at that time.
\item If $\Relax(\es(v))$ is called at a time when all parents of $v$ are complete, the call is accepted, it returns $\delta(v)$, and $v$ is complete afterwards.
\item If an accepted call $\Relax(e)$ leaves $\head(e)$ complete, then $e=\es(\head(e))$, and all tails of $e$ are complete at that time.
\end{enumerate}
\end{lemma}

\begin{proof}
(D1) $\ds(v)=\omega(\es(v))+\sum_{u'}\ds(u')>\ds(u)$, since $\omega(\es(v))>(0,0)$ and all terms are non-negative.
The rest follows.

We first note the following.

\smallskip\noindent$(\ast)$ \emph{Whenever a vertex $h\neq s$ is complete, $\he[h]=\es(h)$.}

\smallskip\noindent
At the moment $h$ became complete, an accepted call with value $\ds(h)$ set $\he[h]$.
It was the first such call, so $\he[h]=\es(h)$ then.
Any later accepted call with head $h$ has a value at most $\hk[h]=\ds(h)$, hence equal to it by Lemma~\ref{lem:labels}(a).
So it was accepted by the equality clause, which requires $e=\he[h]$ and leaves $\he[h]$ unchanged.

(D4) Let $h=\head(e)$.
If $h$ was incomplete before the call, the call is the first accepted call with head $h$ and value $\ds(h)$, so $e=\es(h)$ by definition.
If $h$ was complete before, the value equals $\hk[h]$ and the call was accepted by the equality clause, so $e=\he[h]=\es(h)$ by $(\ast)$.
The tails are complete by Lemma~\ref{lem:labels}(b).

(D2) If $v\ne s$ is complete at time $\tau$, an accepted call at or before $\tau$ made it complete.
By (D4) its tails, the parents of $v$, were complete then.
The claim follows by induction on $\delta(v)$.

(D3) The value computed is $\omega(\es(v))+\sum_u\ds(u)=\ds(v)$.
If $\hk[v]>\ds(v)$, the call is accepted by the strict clause.
Otherwise $v$ is complete, $\he[v]=\es(v)$ by $(\ast)$, and the call is accepted by the equality clause.
\end{proof}

(D3) is the precise form of the observation of the introduction: relaxing $\es(v)$ from the last parent of $v$ makes $v$ complete.
(D4) is its converse: a relaxation that makes a vertex complete comes from one of its parents.
The equality clause is there to make (D4) hold.

\begin{remark}\label{rem:size}
Every finite label is the extended cost of a path-simple derivation.
It is obtained by unfolding the accepted calls: the node for a vertex $x$ at time $\tau$ is assigned the hyperedge of the last accepted call with head $x$ up to time $\tau$, and its children are the tails at the time of that call.
Along a root-to-leaf path of the unfolded tree the labels strictly decrease, since $\omega(e)>(0,0)$, and they were set at strictly earlier times.
If a vertex occurred twice on the path, its earlier label would be smaller than its later one, against Lemma~\ref{lem:labels}(a).
A path-simple derivation has depth at most $n$ and at most two children per node, so sizes stay below $2^{n}$.
\end{remark}

\section{The algorithm}\label{sec:alg}

\begin{figure*}[t]
\centering
\includegraphics[width=0.82\textwidth]{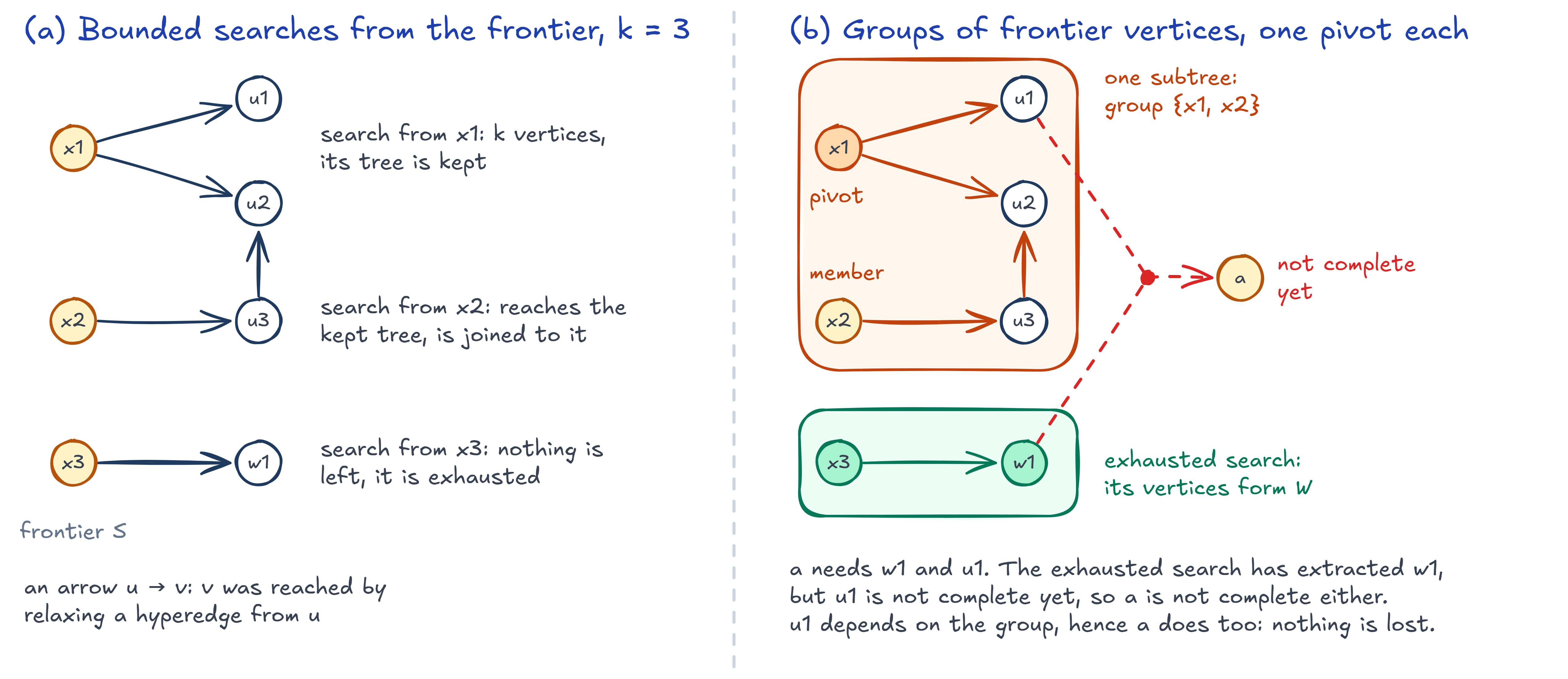}
\caption{Finding pivots with $k=3$. (a) A bounded search starts from every vertex of the frontier $S$. The search from $x_1$ reaches $k$ vertices, and its tree is kept. The search from $x_2$ reaches the kept tree and is joined to it. The search from $x_3$ ends because nothing is left: it is exhausted. (b) The kept tree is cut into subtrees, and the frontier vertices of a subtree form a group with one pivot. The vertex $a$ needs $w_1$ and $u_1$. The exhausted search has extracted $w_1$, but $a$ stays incomplete as long as $u_1$ is. Lemma~\ref{lem:fp} shows that every vertex below the bound is completed by an exhausted search or depends on a group.}
\label{fig:pivots}
\end{figure*}

\begin{figure*}[t]
\centering
\includegraphics[width=0.82\textwidth]{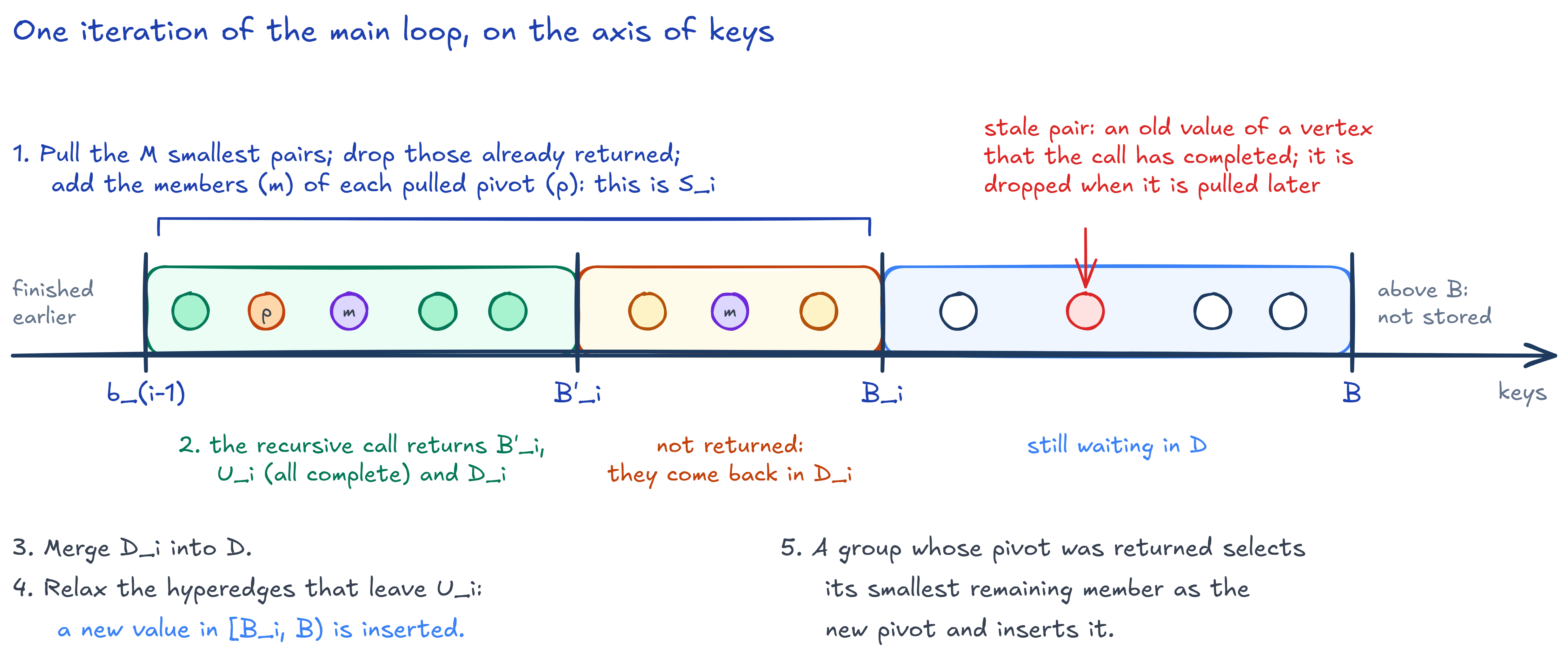}
\caption{Iteration $i$ of the main loop of Algorithm~\ref{alg:bmssp}, drawn on the axis of keys. \textsc{Pull} returns the pairs with the smallest values and a separator $B_i$. Vertices that were returned earlier are dropped, and for every pulled pivot the members of its group below $B_i$ are added; the result is $S_i$. The recursive call completes $U_i$, all vertices that depend on $S_i$ and have true keys below $B'_i$, and returns a structure $\D_i$ for the rest, which is merged into $\D$. The hyperedges that leave $U_i$ are relaxed, and a new value in $[B_i,B)$ is inserted. A group that has lost its pivot selects a new one. A vertex of $U_i$ can leave a stale pair behind in $\D$; it is dropped when it is pulled.}
\label{fig:loop}
\end{figure*}

The algorithm is recursive, as in~\cite{DMSY26}.
A call $\BM(l,B,S)$ at level $l$ receives a bound $B$ and a set $S$ of frontier vertices.
Its task is to complete all vertices with true key below $B$ that depend on $S$.
If there are too many of them, it may stop early.
It then returns a smaller bound $B'$, the vertices below $B'$, and a data structure with the vertices from which the work must continue.
A call has two parts.
It first runs a bounded search from every vertex of $S$ and sorts the frontier into small groups, each with one \emph{pivot} (Algorithm~\ref{alg:fp}, Figure~\ref{fig:pivots}).
It then repeatedly takes the pending vertices with the smallest values from a data structure $\D$, solves them recursively, and relaxes the hyperedges that leave the returned vertices (Algorithm~\ref{alg:bmssp}, Figure~\ref{fig:loop}).
Only the pivot of a group is kept in $\D$; the other members are fetched when the pivot is pulled.
At level $0$ a bounded run of Knuth's algorithm is used (Algorithm~\ref{alg:base}).

\subsection{Parameters and tools}\label{sec:par}

We assume $n\ge4$; smaller instances are solved by Knuth's algorithm.
Let $t\ge2^{7}$ be an integer and $k=\lceil t/\log t\rceil$, with logarithms to base $2$.
Then
\begin{equation}\label{eq:par}
6k\le t,\qquad k\log k\le 2t,\qquad t/k\le\log t,\qquad 2\log t+4\le t .
\end{equation}
Let $L=\lceil(\log n)/t\rceil$.
For a level $l\in\{0,\dots,L\}$ put
\[
\sigma_l=t^{2}2^{lt},\qquad \theta_l=t^{3}2^{lt},\qquad M_l=2t\,2^{(l-1)t}\ \ (l\ge1).
\]
A call at level $l$ receives at most $\sigma_l$ vertices, stops early when it has completed $\theta_l$ vertices, and pulls at most $M_l$ vertices at a time.
The value of $t$ is chosen in Section~\ref{sec:time}.

Lemmas and algorithms of~\cite{DMSY26} are cited by their numbers in the full version (arXiv:2602.07868v2).

\begin{lemma}[Data structure, {\cite[Lemma~3.4]{DMSY26}}]\label{lem:ds}
Let $M\ge1$ be an integer and $B$ a key.
There is a data structure $\D$ with parameter $M$ that holds pairs $\langle x,\beta\rangle$ of a vertex and a key $\beta<B$, at most one pair per vertex, with the following operations, where $N$ is the number of pairs that are ever added.
\begin{description}[leftmargin=1em,itemsep=0pt,style=unboxed]
\item[\textsc{Insert}$(x,\beta)$] adds the pair; if $x$ is present, the smaller value is kept.
\item[\textsc{Merge}$(\D')$] takes a structure $\D'$ of the same kind with a parameter $M'<M/3$, all of whose values are smaller than all values of $\D$, and adds all pairs of $\D'$ to $\D$; for a vertex with two pairs the smaller value is kept.
\item[\textsc{Pull}$()$] removes and returns a set $S'$ of at most $M$ vertices with the smallest values, and a key $\beta^{+}\le B$ such that every value of $S'$ is smaller than $\beta^{+}$ and every remaining value is at least $\beta^{+}$.
$S'$ is non-empty if $\D$ is non-empty, and if nothing remains, $\beta^{+}=B$.
\end{description}
If $M=1$, \textsc{Insert} and \textsc{Pull} take time $O(1+\log N)$.
If $M>1$ and $M\ge\log(N/M)$, \textsc{Insert} takes amortized time $O(\max\{1,\log(N/M)\})$, \textsc{Merge} takes time $O(1+|\D'|)$, and \textsc{Pull} takes time $O(1+|S'|)$.
\end{lemma}

We use the lemma as a black box, with exactly these three operations.
Nothing is ever deleted from $\D$.
Our use is the one of~\cite{DMSY26}: insertions are made also after a merge and with values below the merged ones, the structure of a base case, which has $M=1$, is merged into a structure of level~$1$, and a bound on $N$ is known when a structure is set up (Lemma~\ref{lem:tree}(d)).
An empty structure is set up in constant time, and whether $\D$ is empty is known from the last pull and from whether a pair has been added since.

\begin{lemma}[Tree partition, {\cite[Lemma~A.1]{DMSY26}}, after~\cite{Frederickson85}]\label{lem:part}
Let $F$ be a tree with at least $r\ge1$ vertices.
In linear time one can find subtrees $F_1,\dots,F_p$ of $F$ such that every edge of $F$ lies in exactly one of them and $r\le|V(F_j)|<3r$ for all $j$.
\end{lemma}

A call with arguments $(B,S)$ is subject to two requirements, which are evaluated at the time of the call.
Here $\Sc$ denotes the set of vertices of $S$ that are complete at that time.
\begin{description}[leftmargin=2.2em,itemsep=0pt]
\item[(R1)] $\hd[x]<B$ for every $x\in S$.
\item[(R2)] Every incomplete vertex $v$ with $\delta(v)<B$ belongs to $\Desc(\Sc)$.
\end{description}
(R2) says that everything that is still to be done below $B$ depends on a complete vertex of $S$.
We say that a call of $\Relax(e)$ is made \emph{on behalf of} the tail $u$ if it is made in a loop over the hyperedges $e\in\out(u)$.
All calls of $\Relax$ in the algorithm are of this kind.
The whole algorithm brings the input into normal form and calls $\BM(L,\infty,\{s\})$.

\subsection{The three procedures}

Figure~\ref{fig:algs} states the procedures.
\FP{} runs a bounded search of Dijkstra type from every vertex of $S$.
A search stops when it has reached $k$ vertices; its tree is then kept.
It also stops when it reaches a kept tree; it is then joined to that tree.
If neither happens, the search ends because its heap is empty, and we call it \emph{exhausted}.
The vertices reached by exhausted searches form $W$, and their roots form $Q$.
The kept trees are cut into subtrees with between $k$ and $3k-1$ vertices, and the vertices of $S\setminus Q$ are grouped by subtree.
\BM{} inserts one vertex of each group, its \emph{pivot}, into $\D$.
It then repeatedly pulls the smallest vertices, adds the members of the groups whose pivot was pulled, calls itself on this set, merges the structure that the recursive call returns, and relaxes the hyperedges that leave the returned vertices.
At the end it puts the vertices of $S$ that are not finished back into $\D$ and deals with $W$.

\begin{figure*}[tp]
\begin{minipage}[t]{0.49\textwidth}
\begin{algobox}{Finding pivots}{alg:fp}
\begin{algorithmic}[1]
\Function{FindPivots}{$B,S$}
  \State $\Fbar\gets\emptyset$;\quad $W\gets\emptyset$;\quad $Q\gets\emptyset$
  \ForAll{$x\in S$}
     \State \textbf{if} $x$ lies in a tree of $\Fbar$ \textbf{then continue}
     \State $K\gets$ the tree that consists of $x$
     \State $\mathcal{H}\gets$ a heap that contains $x$ with key $\hd[x]$
     \While{$\mathcal{H}\ne\emptyset$ and $|V(K)|<k$} \label{fp:while}
        \State $u\gets\mathcal{H}.\textsc{ExtractMin}()$
        \ForAll{$e\in\out(u)$} \label{fp:for}
           \State $\beta\gets\Relax(e)$;\quad $v\gets\head(e)$
           \State \textbf{if} $\beta=\bot$ or $\beta\ge B$ \textbf{then continue}
           \State add $v$ to $K$ if it is new;\par make $(u,v)$ the only arc of $K$ that enters $v$ \label{fp:arc}
           \If{$v$ lies in a tree $F$ of $\Fbar$}
              \State replace $F$ by $F\cup K$ \label{fp:merge}
              \State \textbf{go to} line~\ref{fp:next}
           \EndIf
           \State insert $v$ into $\mathcal{H}$ with key $\beta$,\par or decrease its key to $\beta$
        \EndFor
     \EndWhile
     \State \textbf{if} $|V(K)|\ge k$ \textbf{then} add $K$ to $\Fbar$
     \State \textbf{else} $W\gets W\cup V(K)$;\quad $Q\gets Q\cup\{x\}$ \label{fp:exh}
     \State (next $x$) \label{fp:next}
  \EndFor
  \State cut every tree of $\Fbar$ by Lemma~\ref{lem:part} with $r=k$;\par let $F_1,\dots,F_p$ be all subtrees obtained
  \For{$j\gets1$ \textbf{to} $p$}
     \State $P_j\gets\bigl((S\setminus Q)\cap V(F_j)\bigr)\setminus(P_1\cup\dots\cup P_{j-1})$
  \EndFor
  \State \Return $\bigl((P_j)_{j\le p},Q,W\bigr)$
\EndFunction
\end{algorithmic}
\end{algobox}
\begin{algobox}{Base case}{alg:base}
\begin{algorithmic}[1]
\Function{BaseCase}{$B,S$}
  \State $\D.\textsc{Initialize}(1,B)$
  \State $\D.\textsc{Insert}(x,\hd[x])$ for all $x\in S$;\quad $U\gets\emptyset$
  \While{$\D$ is non-empty}
     \State $(\beta^{+},\{u\})\gets\D.\textsc{Pull}()$
     \If{$|U|=\theta_0$}
        \State $\D.\textsc{Insert}(u,\hd[u])$
        \State \Return $(\hd[u],U,\D)$
     \EndIf
     \State $U\gets U\cup\{u\}$
     \ForAll{$e\in\out(u)$}
        \State $\beta\gets\Relax(e)$
        \State \textbf{if} $\beta\ne\bot$ and $\beta<B$ \textbf{then} $\D.\textsc{Insert}(\head(e),\beta)$ \label{bc:insert}
     \EndFor
  \EndWhile
  \State \Return $(B,U,\D)$
\EndFunction
\end{algorithmic}
\end{algobox}
\end{minipage}\hfill
\begin{minipage}[t]{0.49\textwidth}
\begin{algobox}{Bounded multi-source shortest hyperpaths}{alg:bmssp}
\begin{algorithmic}[1]
\Function{BMSSP}{$l,B,S$}
  \Statex \Comment{requires $|S|\le\sigma_l$, $S\neq\emptyset$, (R1), (R2)}
  \If{$l=0$} \Return $\BC(B,S)$ \EndIf
  \State $\bigl((P_j)_{j\le p},Q,W\bigr)\gets\FP(B,S)$
  \State $\D.\textsc{Initialize}(M_l,B)$
  \ForAll{$j$ with $P_j\ne\emptyset$} \label{bm:init}
     \State $p_j\gets\arg\min_{x\in P_j}\hd[x]$;\quad $\D.\textsc{Insert}(p_j,\hd[p_j])$
  \EndFor
  \State $U\gets\emptyset$;\quad $i\gets0$
  \While{$|U|<\theta_l$ and $\D$ is non-empty}
     \State $(\beta^{+},S')\gets\D.\textsc{Pull}()$;\quad $S'\gets S'\setminus U$ \label{bm:filter}
     \ForAll{$j$ with $p_j\in S'$} \label{bm:pick}
        \State $S'\gets S'\cup\{x\in P_j:\hd[x]<\beta^{+}\}$
     \EndFor
     \State \textbf{if} $S'=\emptyset$ \textbf{then continue} \label{bm:void}
     \State $i\gets i+1$;\quad $(B_i,S_i)\gets(\beta^{+},S')$
     \State $(B'_i,U_i,\D_i)\gets\BM(l-1,B_i,S_i)$
     \State $\D.\textsc{Merge}(\D_i)$;\quad $U\gets U\cup U_i$;\quad $J\gets\emptyset$ \label{bm:merge}
     \ForAll{$u\in U_i$ that lie in some $P_j$} \label{bm:remove}
        \State remove $u$ from $P_j$
        \State \textbf{if} $u=p_j$ \textbf{then} $p_j\gets\mathrm{nil}$;\quad $J\gets J\cup\{j\}$
     \EndFor
     \ForAll{$u\in U_i$ and $e\in\out(u)$} \label{bm:relax}
        \State $\beta\gets\Relax(e)$;\quad $v\gets\head(e)$
        \If{$\beta\ne\bot$ and $B_i\le\beta<B$}
           \State $\D.\textsc{Insert}(v,\beta)$ \label{bm:insert}
           \If{$v\in P_j$ for some $j\notin J$, and $\beta<\hd[p_j]$} \label{bm:update}
              \State $p_j\gets v$
           \EndIf
        \EndIf
     \EndFor
     \ForAll{$j\in J$ with $P_j\ne\emptyset$} \label{bm:resel}
        \State $p_j\gets\arg\min_{x\in P_j}\hd[x]$;\quad $\D.\textsc{Insert}(p_j,\hd[p_j])$
     \EndFor
  \EndWhile
  \State \textbf{if} $\D$ is empty \textbf{then} $B'\gets B$ \textbf{else} $B'\gets B'_i$ \label{bm:bprime}
  \ForAll{$x\in S$ with $B'\le\hd[x]<B$} \label{bm:back}
     \State $\D.\textsc{Insert}(x,\hd[x])$
  \EndFor
  \State $W'\gets\{x\in W\setminus U:\hd[x]<B'\}$ \label{bm:wprime}
  \ForAll{$u\in W'$ and $e\in\out(u)$} \label{bm:wrelax}
     \State $\beta\gets\Relax(e)$
     \State \textbf{if} $\beta\ne\bot$ and $B'\le\beta<B$ \textbf{then} $\D.\textsc{Insert}(\head(e),\beta)$ \label{bm:winsert}
  \EndFor
  \State \Return $(B',\ U\cup W',\ \D)$
\EndFunction
\end{algorithmic}
\end{algobox}

\medskip
\small
\emph{Notes.}
All comparisons are between keys.
Every call of \BM{} and of \BC{} has its own structure $\D$, which it returns.
The sets $P_j$ change in line~\ref{bm:remove}; $p_j$ is the pivot of group $j$, and it is nil while $P_j$ is empty.
\end{minipage}
\caption{The three procedures. They follow Algorithms 2--4 of~\cite{DMSY26}, with incidences in place of edges. The differences are the use of $\Relax$ and of keys, the filter in line~\ref{bm:filter} and the test in line~\ref{bm:void} of Algorithm~\ref{alg:bmssp}, the rule for $B'$ in line~\ref{bm:bprime}, and the way in which \BC{} stops.}
\label{fig:algs}
\end{figure*}

\begin{remark}[Differences from the source]\label{rem:diff}
In~\cite{DMSY26} a relaxation changes a label only if the new value is below the bound of the current call.
We let $\Relax$ change the label in every case and test the bound afterwards.

Line~\ref{bm:filter} drops from the pulled set the vertices that an earlier recursive call of the same call of \BM{} has already returned.
Such a vertex can still have a pair in $\D$, with an older and larger value; we call this pair \emph{stale}.
Without the filter a vertex can be returned twice, and then the sets $U_i$ are not disjoint, which the proof of Lemma~\ref{lem:bmssp} and the time analysis use (Section~\ref{sec:sim}).
Removing the pair at once would also work, but it needs a deletion, which Lemma~\ref{lem:ds} does not provide.
We do not claim this observation as a contribution.

In~\cite{DMSY26} the base case returns the separator of its last pull.
Hyperedges that are relaxed after this pull can add smaller values, so we stop one pull later and return the key of the pulled vertex, which is put back.

Line~\ref{bm:update} is taken over from~\cite{DMSY26}.
Our proof does not use it, and the algorithm is correct without this line as well.
\end{remark}

\section{Correctness}\label{sec:correct}

\begin{figure*}[t]
\centering
\includegraphics[width=0.82\textwidth]{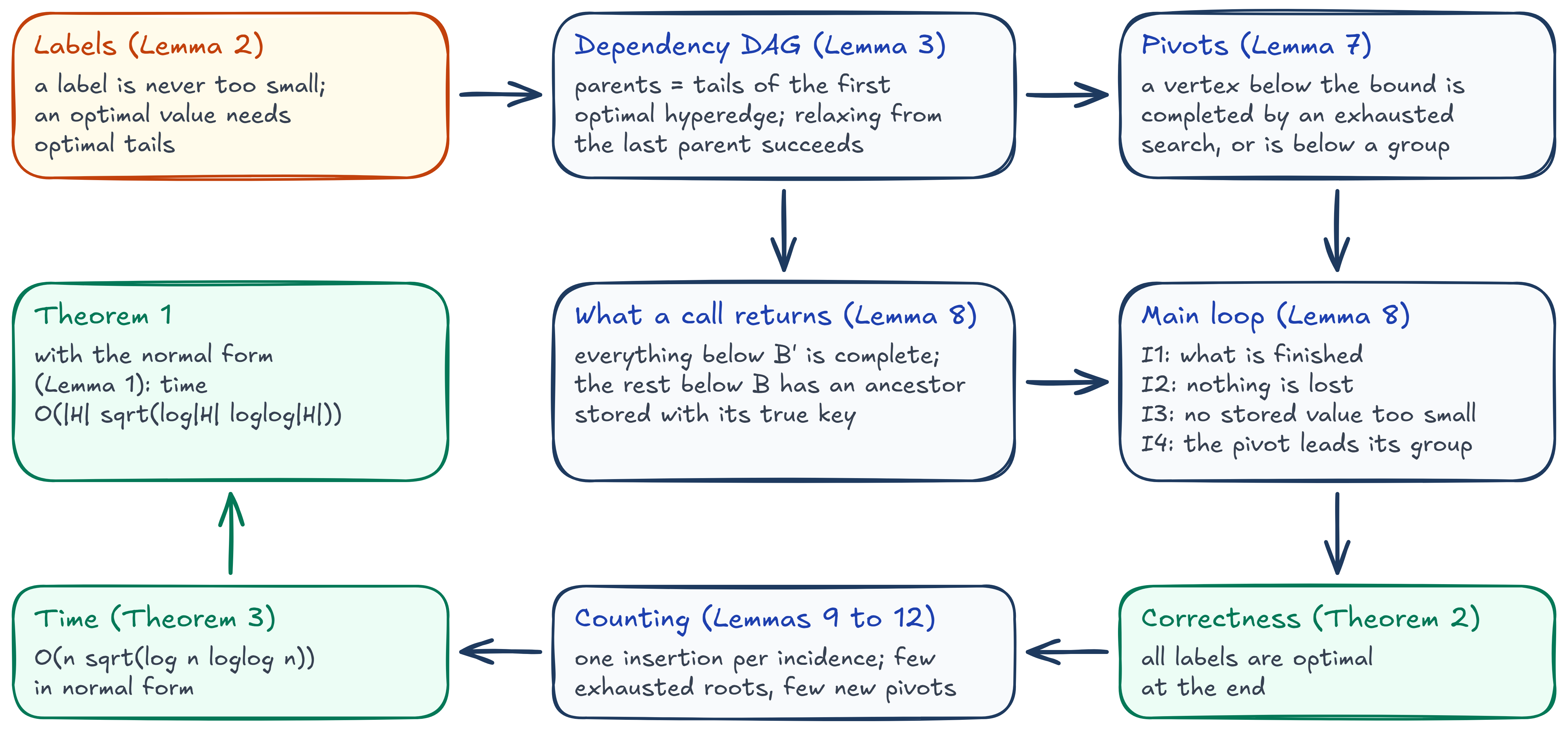}
\caption{Road map of the proof of Theorem~\ref{thm:main}.}
\label{fig:roadmap}
\end{figure*}

Figure~\ref{fig:roadmap} shows how the proof is organized.
The observation about the last parent is used three times, at three time scales.
In \FP{} the events are the extractions in the exhausted searches (Lemma~\ref{lem:fp}).
In \BC{} they are the pulls, and in \BM{} they are the recursive calls (Lemma~\ref{lem:bmssp}).
In each case the core step is the same.
We take a vertex that should be complete or stored, look at the event that handled its last parent, and conclude from (D3) that the relaxation made in that event gave the vertex its optimal label.

A vertex $y$ is \emph{exact} in a structure $\D$ if $y$ is complete and $\D$ holds the pair $\langle y,\delta(y)\rangle$.
In this section a vertex counts as an ancestor of itself and as a descendant of itself; we say \emph{proper} otherwise.

\begin{lemma}\label{lem:obs}
If \textup{(R1)} and \textup{(R2)} hold for $(B,S)$ and $S\ne\emptyset$, then $\Sc\ne\emptyset$ and $\DescB{B}{S}=\DescB{B}{\Sc}$.
\end{lemma}

\begin{proof}
Let $y\in S$ be incomplete.
Then $\delta(y)\le\hd[y]<B$ by (R1), so $y\in\Desc(\Sc)$ by (R2).
This shows $\Sc\neq\emptyset$, and that every descendant of $y$ is a descendant of a vertex of $\Sc$.
\end{proof}

\subsection{Finding pivots}

Consider a call $\FP(B,S)$.
Each execution of the body of the loop over $x\in S$ that reaches line~5 is a \emph{search} with \emph{root} $x$.
A search is \emph{exhausted} if it ends in line~\ref{fp:exh}.
Let $T$ be the set of all vertices that belong to the tree $K$ of some search of the call.
A vertex is \emph{settled} if it is extracted in an exhausted search at a time when it is complete.

\begin{lemma}[Finding pivots]\label{lem:fp}
Suppose that $S\ne\emptyset$ and that \textup{(R1)} and \textup{(R2)} hold when $\FP(B,S)$ is called, and let $P=P_1\cup\dots\cup P_p$ for the sets that it returns.
\begin{enumerate}[label=\textup{(\alph*)},nosep]
\item The sets $P_1,\dots,P_p$ and $Q$ are pairwise disjoint and their union is $S$.
For every $j$, $F_j$ is a tree with $P_j\subseteq V(F_j)\subseteq T$ and $|V(F_j)|<3k$, and no two of the trees $F_1,\dots,F_p$ share an edge.
\item $W\subseteq T\subseteq\DescB{B}{S}$, $|W|\le(k-1)|Q|$, $p\,(k-1)<|T|$ and $p<3|S|$.
\item Every $v\in\DescB{B}{S}$ is settled, or belongs to $\Desc(P\cap\Sc)$.
A settled vertex belongs to $W$ and is complete at the return.
\item Let $\Pc$ be the set of vertices of $P$ that are complete at the return. Then $\DescB{B}{P}=\DescB{B}{\Pc}$.
\item Every call of $\Relax$ is made on behalf of a vertex of $T$.
The running time is $O\bigl((p+|Q|)\,k\log k\bigr)$.
\end{enumerate}
\end{lemma}

\emph{Idea of the proof.}
Part (c) replaces the statement of~\cite{DMSY26} that an exhausted search from a complete root completes everything below the root.
Suppose that $a$ is a vertex below the bound that is neither settled nor below a pivot, with the smallest true key.
Then every parent of $a$ is settled or was complete from the start.
Look at the parent that is settled last.
When it is extracted, $\es(a)$ is relaxed with all parents complete, so $a$ becomes complete and enters the heap of that search.
The search is exhausted, so $a$ is extracted in it, and $a$ is settled.

\begin{proof}
\emph{One search.}
Fix a search with root $x$.
We show the following.
\begin{description}[leftmargin=2.4em,itemsep=1pt,topsep=2pt]
\item[(S1)] The keys of the extracted vertices increase, and an accepted call made in the search never has a head that was extracted earlier in the search.
\item[(S2)] $K$ is a tree at all times. Its vertices are $x$ and the heads of the accepted calls of the search that returned a key below $B$. Every vertex of $K$ other than $x$ has one entering arc, which comes from an extracted vertex.
\item[(S3)] If the search is exhausted, every vertex of $K$ is extracted in it, and every hyperedge that leaves an extracted vertex is relaxed at that time.
\end{description}
Let $u$ be extracted, and let a call $\Relax(e)$ on its behalf be accepted with value $val$ and head $v$.
By (L), $val>\hk[u]$, so the returned key is larger than $\hd[u]$.
Hence all keys that enter the heap or are decreased while $u$ is processed are larger than $\hd[u]$, and the extracted keys increase.
Suppose that $v$ is $u$ or was extracted before $u$, and that this is the first accepted call of the search with such a head.
Then the label $\kappa$ of $v$ is the one it had when it was extracted, and $\langle\kappa,v\rangle\le\hd[u]$ gives $\kappa\le\hk[u]<val$, whereas acceptance requires $val\le\kappa$.
This proves (S1).
In particular, the label of an extracted vertex does not change during the rest of the search, and the key of a vertex in the heap is its current key.
For (S2), a vertex $v$ enters $K$ with an arc from the vertex that is being extracted.
If a later call with head $v$ is accepted, $v$ has not been extracted by (S1), so no arc leaves $v$, and replacing the arc that enters $v$ keeps $K$ a tree.
(S3) holds because an exhausted search never leaves the loop in line~\ref{fp:for} early, and it ends with an empty heap.

\emph{The trees.}
The trees of $\Fbar$ are pairwise disjoint.
Indeed, a search starts outside all of them, and it ends as soon as it adds a vertex $v$ of a tree $F$ of $\Fbar$ to $K$.
At that moment $K$ without $v$ is a tree that is disjoint from $F$, and the arc that enters $v$ joins it to $F$, so $F\cup K$ is a tree.
A search adds at most one vertex to $K$ for each relaxed hyperedge, and $|V(K)|<k$ before each extraction, so $|V(K)|\le k+1$ always.

\emph{Part (a).}
Let $x\in S$.
Either $x$ lies in a tree of $\Fbar$ when its turn comes, or it is the root of a search, and then it ends in a tree of $\Fbar$ or in $Q$.
So every vertex of $S\setminus Q$ lies in a tree of $\Fbar$.
Such a tree has at least $k\ge2$ vertices, hence every vertex of it lies in one of the subtrees of Lemma~\ref{lem:part}.
So $S\setminus Q=P_1\cup\dots\cup P_p$, and the sets are disjoint by construction.
The rest of (a) is Lemma~\ref{lem:part}.

\emph{Part (b).}
$W\subseteq T$ holds by definition, and an exhausted search has $|V(K)|\le k-1$, which gives $|W|\le(k-1)|Q|$.
Each $F_j$ has at least $k-1$ edges, and the trees of $\Fbar$ have fewer edges than vertices, so $p\,(k-1)<|V(\Fbar)|\le|T|$.
Every tree of $\Fbar$ is the union of the trees $K$ of searches that are not exhausted, so $|V(\Fbar)|\le(k+1)|S|$ and $p<3|S|$.

It remains to show $T\subseteq\DescB{B}{S}$.
Let $z\in T$.
Its key was below $B$ at some time, by (R1) for a root and by (S2) otherwise, so $\delta(z)<B$.
If $z$ is incomplete at the return, it was incomplete at the call, and $z\in\Desc(\Sc)$ by (R2).
Otherwise we use induction on $\delta(z)$.
If $z\in S$ we are done.
If not, $z$ is the head of an accepted call of some search.
The last accepted call with head $z$ during the call of \FP{} leaves $z$ with the label it has at the return, so $z$ is complete after it.
By (D4), the extracted vertex $u$ on whose behalf it was made is a parent of $z$ and is complete.
As $u\in T$ and $\delta(u)<\delta(z)$, induction gives $u\in\Desc(S)$, hence $z\in\Desc(S)$.

\emph{Part (c).}
A settled vertex is extracted in an exhausted search, so it belongs to $W$, and it is complete from then on.
By Lemma~\ref{lem:obs}, $\DescB{B}{S}=\DescB{B}{\Sc}$.
Suppose that some vertex of this set is neither settled nor in $\Desc(P\cap\Sc)$, and let $a$ be such a vertex with the smallest true key.

First, $a\notin\Sc$.
A vertex of $\Sc\cap Q$ is the root of an exhausted search; it is extracted first, and it is complete then, so it is settled.
A vertex of $\Sc\setminus Q$ belongs to $P$ by (a), hence to $P\cap\Sc$.

So $a$ is a proper descendant of a vertex of $\Sc$, and it has a parent in $\Desc(\Sc)$.
Let $w$ be a parent of $a$; then $\delta(w)<\delta(a)<B$.
If $w\in\Desc(\Sc)$, then by the choice of $a$ it is settled or lies in $\Desc(P\cap\Sc)$.
The second case would put $a$ in $\Desc(P\cap\Sc)$, so $w$ is settled.
If $w\notin\Desc(\Sc)$, then $w$ was complete at the call by (R2).
For each settled parent fix a time at which it is extracted in an exhausted search while complete, and let $w^{*}$ be the settled parent for which this time $\tau$ is latest.
This is the last parent of $a$.

At time $\tau$ all parents of $a$ are complete.
By (S3) the call $\Relax(\es(a))$ is made on behalf of $w^{*}$ at that time.
By (D3) it is accepted and returns $\delta(a)<B$, and $a$ is complete from then on.
The search is exhausted, so it is not joined to a tree of $\Fbar$; hence $a$ is in no such tree at that moment, $a$ is added to $K$, and by (S1) it is in the heap with key $\delta(a)$.
By (S3) it is extracted later in the same search.
So $a$ is settled, a contradiction.

\emph{Part (d).}
Let $y\in P$ be incomplete at the return.
Then $y\in\DescB{B}{S}$ by (R1) and (R2), and $y$ is not settled, so $y\in\Desc(P\cap\Sc)\subseteq\Desc(\Pc)$ by (c).
Hence the descendants of $y$ are descendants of vertices of $\Pc$.

\emph{Part (e).}
Relaxations are made on behalf of extracted vertices, which belong to $K$.
A search extracts each vertex of $K$ at most once and relaxes at most two hyperedges for it, and its heap has at most $k+1$ elements.
So a search takes time $O(|V(K)|\log k)$.
For an exhausted search this is $O(k\log k)$.
For any other search, all vertices of $K$ except at most one are new vertices of $\Fbar$, and there is at least one new vertex, the root.
So these searches take time $O(|V(\Fbar)|\log k)$ in total, and $|V(\Fbar)|\le\sum_j|V(F_j)|<3kp$.
A vertex of $S$ that is skipped costs constant time, and $|S|\le|Q|+3kp$ by (a).
Cutting the trees and forming the sets $P_j$ takes time linear in $|V(\Fbar)|+|S|$.
\end{proof}

\subsection{The recursion}

\begin{lemma}[BMSSP]\label{lem:bmssp}
Let $0\le l\le L$, and suppose that $S\ne\emptyset$ and that \textup{(R1)} and \textup{(R2)} hold when $\BM(l,B,S)$ is called.
Then the call terminates and returns $(B',U,\D)$ such that the following holds at the return.
\begin{enumerate}[label=\textup{(\alph*)},nosep]
\item $B'\le B$, $U=\DescB{B'}{S}$, $U\ne\emptyset$, and every vertex of $U$ is complete.
\item Every $v\in\Desc(S)$ with $B'\le\delta(v)<B$ has an ancestor, possibly $v$ itself, that is exact in $\D$.
\item Every pair $\langle x,\beta\rangle$ of $\D$ satisfies $B'\le\beta<B$, $\beta\ge\hd[x]$ and $x\in\Desc(S)$.
\item Every $x\in S\setminus U$ has a pair in $\D$, and its value is $\hd[x]$.
\item If $\D$ is empty, then $B'=B$. If $\D$ is non-empty, then $|U|\ge\theta_l$.
\item Every call of $\Relax$ made during the call, including its recursive calls, is made on behalf of a vertex of $\DescB{B}{S}$.
\item If $l\ge1$, the sets $U_1,U_2,\dots$ returned by the recursive calls are non-empty, and they and $W'$ are pairwise disjoint.
\end{enumerate}
If in addition $|S|\le\sigma_l$, then every recursive call receives at most $\sigma_{l-1}$ vertices, and $|U|\le3\theta_l$.
\end{lemma}

We call the call \emph{full} if the returned structure is empty, and \emph{partial} otherwise.
Condition (b) says that the returned structure is a frontier for what is left below $B$.
Condition (d) says that no vertex of $S$ is lost.

\begin{proof}
We use induction on $l$.

\emph{The base case, $l=0$.}
Let $Z=\DescB{B}{S}$, which equals $\DescB{B}{\Sc}$ by Lemma~\ref{lem:obs}, and let $z_1,z_2,\dots$ be its vertices in increasing order of true key.
Every vertex that ever has a pair in $\D$ lies in $Z$.
For a vertex of $S$ this holds by (R1).
A vertex $z$ that is inserted in line~\ref{bc:insert} has a key below $B$.
If it is incomplete, it lies in $\Desc(\Sc)$ by (R2).
If the accepted call left it complete, the pulled vertex $u$ on whose behalf the call was made is a parent of $z$ by (D4), and $u\in Z$ by induction over time.

We claim: for $j\le\min\{|Z|,\theta_0+1\}$, the $j$-th pull returns $z_j$, and $z_j$ is complete then.
Assume this for all smaller indices; so $z_1,\dots,z_{j-1}$ are the vertices pulled so far, and they were added to $U$.
A pulled vertex never receives a pair again: an accepted call with such a head $h$, made on behalf of a vertex $u$ that was pulled later, would have a value larger than $\hk[u]=\ds(u)\ge\ds(h)=\hk[h]$ by (L), which is not accepted.
If $z_j\in\Sc$, the pair $\langle z_j,\delta(z_j)\rangle$ has been in $\D$ since the start.
Otherwise $z_j$ has a parent in $\Desc(\Sc)$.
The parents of $z_j$ in $\Desc(S)$ have smaller true keys, so they are among $z_1,\dots,z_{j-1}$ and were complete when they were pulled; the other parents were complete at the call by (R2).
When the last of the pulled parents was pulled, $\Relax(\es(z_j))$ was called with all parents complete, so by (D3) the pair $\langle z_j,\delta(z_j)\rangle$ was inserted.
In both cases $\D$ holds $z_j$ with value $\delta(z_j)$, and $z_j$ is complete.
Every other pair belongs to a vertex of $Z\setminus\{z_1,\dots,z_j\}$, and its value is at least the true key of that vertex, which is larger than $\delta(z_j)$.
So the pull returns $z_j$.

If $|Z|\le\theta_0$, all vertices of $Z$ are pulled, $\D$ is then empty, and the call returns $B'=B$, $U=Z$ and an empty structure.
Otherwise the pull number $\theta_0+1$ returns $z^{+}=z_{\theta_0+1}$, which is put back, and the call returns $B'=\delta(z^{+})$ and $U=\{z_1,\dots,z_{\theta_0}\}=\DescB{B'}{S}$.
This gives (a), (e) and (f), and $U\neq\emptyset$ because $\theta_0\ge1$.
Every pair of the returned structure belongs to a vertex of $Z\setminus U$, so its value is at least $\delta(z^{+})=B'$; it is below $B$, and it is at least the current key because labels never increase.
This is (c).
For (d), let $x\in S\setminus U$.
Its pair was never removed for good, and whenever its label changed, the new key was below $B$ and was inserted.
For (b), suppose that it fails, and let $v$ be a counterexample with the smallest true key; then $v\in Z\setminus U$.
If $v\in\Sc$, the pair $\langle v,\delta(v)\rangle$ is in $\D$, a contradiction.
Otherwise let $w$ be a parent of $v$ in $\Desc(S)$.
If $\delta(w)\ge B'$, then $w$ is not a counterexample, so an ancestor of $w$ is exact in $\D$, which is impossible.
So all parents of $v$ in $\Desc(S)$ are in $U$, there is at least one, and the other parents were complete at the call.
When the last of them was pulled, the pair $\langle v,\delta(v)\rangle$ was inserted by (D3), and it was not removed for good.
So $v$ is exact in $\D$, a contradiction.

\emph{The recursive case, $l\ge1$.}
We use Lemma~\ref{lem:fp} for the call of \FP{}, with $\Sc$ referring to the time of the call of \BM{}.
Let $\Pini_j$ be the set $P_j$ as returned by \FP{}, and $\Pini$ their union.
A vertex is a \emph{member} if it currently belongs to some $P_j$.
We note two facts.

\smallskip\noindent$(\star)$ \emph{At any time after \FP{} returns, every incomplete vertex $v$ with $\delta(v)<B$ lies in $\Desc(\Pini)$.}
Such a $v$ was incomplete at the call, so $v\in\DescB{B}{S}$ by (R2), and it is not settled; Lemma~\ref{lem:fp}(c) applies.

\smallskip\noindent$(\star\star)$ \emph{Every value that is ever stored in $\D$ for a vertex $x$ is below $B$ and is at least the current key $\hd[x]$, hence at least $\delta(x)$.}
A stored value is the key of $x$ at the moment of an insertion, or the key just returned by \Relax, or it comes from a merged structure $\D_i$, for which (c) holds; and labels never increase.

\smallskip
An execution of the body of the main loop is an \emph{iteration} if it makes a recursive call, and \emph{void} if it stops in line~\ref{bm:void}.
The index $i$ counts the iterations; iteration $0$ is the initialization.
Let $b_0=\min_{x\in\Pini}\hd[x]$ at the initialization, with $b_0=B$ if $\Pini=\emptyset$, let $b_i=B'_i$ for $i\ge1$, and let $U^{(i)}=U_1\cup\dots\cup U_i$.
We prove that the following holds at the end of iteration $i$, for every $i\ge0$ for which the iteration exists.
\begin{description}[leftmargin=2.2em,itemsep=1pt]
\item[(I1)] $U^{(i)}=\DescB{b_i}{\Pini}$, all its vertices are complete, and the members are the vertices of $\Pini\setminus U^{(i)}$.
\item[(I2)] Every $v\in\Desc(\Pini)$ with $b_i\le\delta(v)<B$ has an ancestor, possibly $v$ itself, that is exact in $\D$ or is a complete member.
\item[(I3)] Every vertex of $\D$ belongs to $\Desc(\Pini)$, and every value stored in $\D$ is at least $b_i$.
\item[(I4)] For every non-empty $P_j$, the pivot $p_j$ is a member of $P_j$ and has a pair in $\D$. If $\beta_j$ is the value of this pair, then $\beta_j\le\delta(y)$ for every complete $y\in P_j$ such that no ancestor of $y$, including $y$ itself, is exact in $\D$.
\end{description}
Moreover $b_i>b_{i-1}$ for $i\ge1$.
(I1) says what is finished, (I2) that nothing below $B$ is lost, (I3) that no stored value is too small, and (I4) that the pivot of a group is pulled before any member that is still needed.
They have two consequences, which hold whenever (I1)--(I4) hold with $U=U^{(i)}$.

\smallskip\noindent$(\dagger)$ \emph{No vertex of $U^{(i)}$ is exact in $\D$, and no member lies in $U^{(i)}$.}
The true key of a vertex of $U^{(i)}$ is below $b_i$ by (I1), and a stored value is at least $b_i$ by (I3).

\smallskip\noindent$(\mathrm{P})$ \emph{Suppose that a pull returns the bound $\beta^{+}$, and let $S'$ be the set after line~\ref{bm:pick}. Then every $v\in\Desc(\Pini)$ with $b_i\le\delta(v)<\beta^{+}$ has a complete ancestor in $S'$.}
By (I2), $v$ has an ancestor $y$ that is exact in $\D$ or is a complete member.
If $y$ is exact in $\D$, its stored value $\delta(y)\le\delta(v)$ is below $\beta^{+}$, so $y$ is pulled, and it is not dropped by the filter, by $(\dagger)$.
Otherwise $y$ is a complete member of some $P_j$.
If some ancestor of $y$, possibly $y$ itself, is exact in $\D$, we argue with that ancestor.
If not, (I4) gives $\beta_j\le\delta(y)<\beta^{+}$, so the pair of $p_j$ is pulled; $p_j$ is a member and stays in $S'$, and line~\ref{bm:pick} adds $y$, because $\hd[y]=\delta(y)<\beta^{+}$.

\smallskip
\emph{Void executions.}
In a void execution every pulled vertex lies in $U$, and nothing else changes.
By $(\dagger)$ no pulled vertex is exact in $\D$ and none is a pivot.
So (I1)--(I4), once they hold at the end of iteration $i$, hold until iteration $i+1$ begins, and also when the loop ends.

\emph{Iteration $0$.}
By Lemma~\ref{lem:fp}(d), every $v\in\DescB{B}{\Pini}$ has an ancestor $y\in\Pc$.
This $y$ is a complete member, which is (I2), and $\delta(v)\ge\delta(y)=\hd[y]\ge b_0$, which gives (I1) with $U^{(0)}=\emptyset$.
$\D$ holds exactly the pivots, with their keys; they have finite labels by (R1), so they lie in $\Desc(\Pini)$, and their values are at least $b_0$.
This is (I3), and (I4) holds because $\beta_j=\min_{x\in P_j}\hd[x]$.

\emph{Iteration $i\ge1$: the recursive call.}
Assume (I1)--(I4) at the end of iteration $i-1$; they hold when the pull of iteration $i$ is made.
Every $x\in S_i$ satisfies $\hd[x]<B_i$: for a pulled vertex by $(\star\star)$, and for a vertex added in line~\ref{bm:pick} by the test in that line.
This is (R1) for $(B_i,S_i)$.
For (R2), let $v$ be incomplete with $\delta(v)<B_i$.
Then $v\in\Desc(\Pini)$ by $(\star)$ and $\delta(v)\ge b_{i-1}$ by (I1), so $v$ has a complete ancestor in $S_i$ by $(\mathrm{P})$.
By the induction hypothesis the recursive call returns $(B'_i,U_i,\D_i)$ with (a)--(f).
The precondition of \textsc{Merge} holds: after the pull every value of $\D$ is at least $B_i$, and every value of $\D_i$ is below $B_i$ by (c).

Every $x\in S_i$ lies in $\Desc(\Pini)\setminus U^{(i-1)}$: a pulled vertex by (I3) and the filter, and an added vertex because it is a member.
So $\delta(x)\ge b_{i-1}$ by (I1), and the same holds for every vertex of $\Desc(S_i)$.
As $U_i\ne\emptyset$ and its vertices have true keys in $[b_{i-1},B'_i)$, we get $b_i>b_{i-1}$ and $U_i\cap U^{(i-1)}=\emptyset$.

\emph{\textup{(I1)} for $i$.}
$U_i=\DescB{b_i}{S_i}\subseteq\DescB{b_i}{\Pini}$, and all these vertices are complete.
Conversely let $v\in\DescB{b_i}{\Pini}$ with $\delta(v)\ge b_{i-1}$.
As $b_i\le B_i$, $(\mathrm{P})$ gives an ancestor of $v$ in $S_i$, so $v\in\DescB{b_i}{S_i}=U_i$.
Line~\ref{bm:remove} removes from the groups exactly the members that lie in $U_i$.

\emph{\textup{(I3)} for $i$.}
A pair that is in $\D$ at the end of iteration $i$ and was there before the pull has a value of at least $B_i\ge b_i$.
A pair from $\D_i$ has a value of at least $B'_i=b_i$ and a vertex in $\Desc(S_i)\subseteq\Desc(\Pini)$, by (c).
A pair inserted in line~\ref{bm:insert} has a value of at least $B_i$.
Its vertex lies in $\Desc(\Pini)$: by $(\star)$ if it is incomplete after the call of \Relax, and otherwise because $u\in U_i$ is one of its parents, by (D4).
A pivot selected in line~\ref{bm:resel} is a member, so its key is at least $b_i$ by (I1).

\emph{\textup{(I2)} for $i$.}
Suppose that (I2) fails at the end of iteration $i$, and let $v$ be a counterexample with the smallest true key.

\emph{Step 1: $\delta(v)\ge B_i$.}
Otherwise $b_{i-1}<b_i\le\delta(v)<B_i$, and $v\in\Desc(S_i)$ by $(\mathrm{P})$.
By (b) for the recursive call, an ancestor of $v$ is exact in $\D_i$.
After the merge it is exact in $\D$, because no smaller value is stored for it, by $(\star\star)$; and nothing is removed from $\D$ during the rest of the iteration.

\emph{Step 2: $v$ has a parent in $U_i$.}
By (I2) for $i-1$, at the pull some ancestor $y$ of $v$ was exact in $\D$ or was a complete member.
If $y$ was exact and was not pulled, it is still exact.
If $y$ was a complete member and $y\notin U_i$, it still is.
Both are excluded, so $y$ was pulled, and then $y\in S_i$ by $(\dagger)$, or $y\in U_i$.
In both cases $y\in\Desc(S_i)$ and $\delta(y)<B_i\le\delta(v)$.
So $v$ is a proper descendant of $y$, and it has a parent $w_0\in\Desc(S_i)$.

Let $w$ be a parent of $v$ in $\Desc(\Pini)$.
If $\delta(w)\ge b_i$, then $w$ is not a counterexample, so an ancestor of $w$, which is an ancestor of $v$, is exact in $\D$ or is a complete member; this is excluded.
So $\delta(w)<b_i$ and $w\in U^{(i)}$ by (I1).
For $w_0$ we also have $\delta(w_0)\ge b_{i-1}$, hence $w_0\in U_i$.
A parent of $v$ outside $\Desc(\Pini)$ is complete from the return of \FP{} on, by $(\star)$.

\emph{Step 3.}
The loop in line~\ref{bm:relax} of iteration $i$ calls $\Relax(\es(v))$ on behalf of $w_0$.
At that time all parents of $v$ are complete, by Step 2.
By (D3) the call is accepted and returns $\delta(v)$, and $B_i\le\delta(v)<B$, so line~\ref{bm:insert} inserts $\langle v,\delta(v)\rangle$.
By $(\star\star)$ no smaller value is stored for $v$, so $v$ is exact in $\D$ at the end of the iteration, a contradiction.

\emph{\textup{(I4)} for $i$.}
Let $P_j\ne\emptyset$ at the end of iteration $i$, and let $\pi$ be the pivot of group $j$ at the pull.
If $\pi\in U_i$, line~\ref{bm:remove} puts $j$ into $J$, and line~\ref{bm:resel} selects a member and inserts it.
If $\pi\notin U_i$, then $\pi$ is still a member.
Its pair is still in $\D$ if it was not pulled; if it was pulled, then $\pi\in S_i\setminus U_i$, and by (d) the merged structure $\D_i$ holds $\pi$.
Line~\ref{bm:update} replaces a pivot only by a member that has just been inserted.
So the pivot is a member with a pair in $\D$.

Now let $y\in P_j$ be complete at the end of iteration $i$, such that no ancestor of $y$, including $y$ itself, is exact in $\D$ at that time.
We note: \emph{if $z$ is an ancestor of $y$, possibly $y$ itself, and $z\in\Desc(S_i)\setminus U_i$, then $\delta(z)\ge B_i$.}
Indeed $\delta(z)\ge B'_i$ because $z\notin U_i$, and if $\delta(z)<B_i$, then (b) for the recursive call gives an ancestor of $z$ that is exact in $\D_i$, hence in $\D$ at the end of the iteration; it is an ancestor of $y$.

\emph{Claim 1: $y$ was complete at the end of iteration $i-1$.}
Suppose not.
Then $y$ became complete during iteration $i$, by an accepted call $\Relax(\es(y))$ made on behalf of a parent $u$ of $y$, and all parents of $y$ were complete then, by (D4).
If the call was made in line~\ref{bm:relax}, then $u\in U_i$.
If it was made inside the recursive call, then $u\in\DescB{B_i}{S_i}$ by (f).
In this case, if $\delta(u)\ge B'_i$, an ancestor of $u$ is exact in $\D_i$ by (b), and it is an ancestor of $y$ that is exact in $\D$, which is excluded.
So $u\in U_i$ in this case too, and line~\ref{bm:relax} calls $\Relax(\es(y))$ on behalf of $u$ after the recursive call.
In both cases there is a call of $\Relax(\es(y))$ in line~\ref{bm:relax} at a time when all parents of $y$ are complete.
By (D3) it returns $\delta(y)$.
We have $y\in\Desc(u)\subseteq\Desc(S_i)$ and $y\notin U_i$, so $\delta(y)\ge B_i$ by the note, and $\delta(y)<B$ by (R1).
So line~\ref{bm:insert} inserts $\langle y,\delta(y)\rangle$, and $y$ is exact in $\D$, a contradiction.

\emph{Claim 2: $y$ had no ancestor that was exact in $\D$ at the end of iteration $i-1$.}
Suppose that $a$ was one.
It is not exact in $\D$ now, and a pair leaves $\D$ only through a pull, so its pair was pulled in iteration $i$, and $a\in S_i$ by $(\dagger)$.
If $a\notin U_i$, then $\delta(a)\ge B_i$ by the note, but the stored value $\delta(a)$ of a pulled pair is below $B_i$.
So $a\in U_i$, and $y\ne a$.
Let $a=c_0,c_1,\dots,c_r=y$ be a path in the dependency DAG.
Let $m$ be the largest index with $\delta(c_m)<B'_i$; then $m<r$, $c_m\in\DescB{B'_i}{S_i}=U_i$, and $c_{m+1}\in\Desc(S_i)\setminus U_i$.
So $B_i\le\delta(c_{m+1})\le\delta(y)<B$, by the note.
By Claim 1 and (D2), $c_{m+1}$ and all its parents were complete before iteration $i$.
Line~\ref{bm:relax} calls $\Relax(\es(c_{m+1}))$ on behalf of $c_m$; by (D3) it returns $\delta(c_{m+1})$, and line~\ref{bm:insert} inserts this pair.
So $c_{m+1}$, an ancestor of $y$, is exact in $\D$, a contradiction.

\emph{Claim 3: $\beta_j\le\delta(y)$.}
By the two claims and (I4) for $i-1$, the value $\beta^{\mathrm{old}}_j$ of the pair of $\pi$ at the pull satisfies $\beta^{\mathrm{old}}_j\le\delta(y)$.
If the pivot is selected in line~\ref{bm:resel}, then $\beta_j\le\min_{x\in P_j}\hd[x]\le\hd[y]=\delta(y)$.
Otherwise $\pi\notin U_i$.
The value stored for $\pi$ does not increase: it stays, or it is replaced by a smaller one, or the pair is pulled and comes back through $\D_i$ with the current key of $\pi$, which is at most $\beta^{\mathrm{old}}_j$ by $(\star\star)$.
Each time line~\ref{bm:update} replaces a pivot $p'$ by $v$, the value stored for $v$ is at most $\beta<\hd[p']$, which is at most the value stored for $p'$.
So $\beta_j\le\beta^{\mathrm{old}}_j$.

\emph{Termination.}
The sets $U_i$ are non-empty and disjoint, so there are at most $n$ iterations; let $q$ be their number.
Pairs are added to $\D$ only in iterations, and every execution of the loop body removes at least one pair, so the loop terminates.

\emph{After the loop.}
(I1)--(I4) hold with $i=q$.
We claim
\begin{equation}\label{eq:A}
U^{(q)}=\DescB{B'}{\Pini}\qquad\text{and}\qquad b_q\le B'\le B .
\end{equation}
If $\D$ is non-empty, the loop ended because $|U|\ge\theta_l$, so $q\ge1$, $B'=b_q$, and~\eqref{eq:A} is (I1).
If $\D$ is empty, then $B'=B$.
By (I4) all groups are empty, so there are no members, and nothing is exact in $\D$.
By (I2) there is no $v\in\Desc(\Pini)$ with $b_q\le\delta(v)<B$, and~\eqref{eq:A} follows from (I1).

\emph{Parts (a), (e), (f), (g).}
Let $v\in\DescB{B'}{S}$.
By Lemma~\ref{lem:fp}(c), either $v$ is in $W$ and complete, so that $\hd[v]=\delta(v)<B'$ and $v\in U^{(q)}\cup W'$, or $v\in\Desc(\Pini)$ and $v\in U^{(q)}$ by~\eqref{eq:A}.
Conversely, $U^{(q)}\subseteq\DescB{B'}{S}$ by~\eqref{eq:A}, because $\Pini\subseteq S$, and it is complete.
Let $x\in W'$.
Then $x\in\Desc(S)$ by Lemma~\ref{lem:fp}(b) and $\delta(x)\le\hd[x]<B'$.
If $x$ were incomplete, then $x\in\DescB{B'}{\Pini}=U^{(q)}$ by $(\star)$, but $x\notin U$.
So $W'$ is complete, and the returned set is $\DescB{B'}{S}$.
It is non-empty.
If $q\ge1$ it contains $U_1$.
If $\Pini\ne\emptyset$, the first pull returns a non-empty set and nothing is dropped, so $q\ge1$.
If $q=0$, then $\Pini=\emptyset$, $\D$ is empty, $B'=B$, and $W'\supseteq Q=S$ by (R1).
This proves (a).
Lines~\ref{bm:back} and~\ref{bm:winsert} insert only values in $[B',B)$.
So the returned structure is empty if and only if $\D$ is empty when the loop ends, and (e) follows from line~\ref{bm:bprime} and the loop condition.
(g) was shown above for the sets $U_i$, and $W'$ is disjoint from $U^{(q)}$ by definition.
For (f): relaxations are made by \FP{} on behalf of vertices of $T\subseteq\DescB{B}{S}$, by the recursive calls on behalf of vertices of $\DescB{B_i}{S_i}\subseteq\DescB{B}{S}$, in line~\ref{bm:relax} on behalf of vertices of $U_i$, and in line~\ref{bm:wrelax} on behalf of vertices of $W'$.

\emph{Part (c).}
When the loop ends, every pair of $\D$ has a vertex in $\Desc(\Pini)\subseteq\Desc(S)$ and a value in $[b_q,B)$, and $B'=b_q$ unless $\D$ is empty.
Line~\ref{bm:back} adds pairs of vertices of $S$, and line~\ref{bm:winsert} adds a pair for the head $x$ of a hyperedge after an accepted call on behalf of some $u\in W'$.
If $x$ is incomplete then, $x\in\Desc(\Sc)$ by (R2); otherwise $u$ is a parent of $x$ by (D4) and $u\in\Desc(S)$.
The values are at least the current keys by $(\star\star)$.

\emph{Part (d).}
Let $x\in S\setminus(U\cup W')$.
Then $\hd[x]<B$ by (R1), and $\hd[x]\ge B'$ in line~\ref{bm:back} and at the return, because otherwise $x\in\DescB{B'}{S}$, which is the returned set.
So line~\ref{bm:back} inserts $x$ with its key.
If the label of $x$ changes later, this happens in line~\ref{bm:wrelax}, the new key is in $[B',B)$, and it is inserted.

\emph{Part (b).}
Suppose that (b) fails, and let $v$ be a counterexample with the smallest true key.
Then $B'<B$, so $\D$ is non-empty when the loop ends and $B'=b_q$.
A pair that is exact in $\D$ when the loop ends is exact at the return.

Suppose first that $v\in\Desc(\Pini)$.
By (I2), an ancestor $y$ of $v$ is exact in $\D$ when the loop ends, or is a complete member.
In the second case $y\in S$, and $B'\le\delta(y)=\hd[y]<B$ by (I1) and (R1), so line~\ref{bm:back} inserts $\langle y,\delta(y)\rangle$.
In both cases $y$ is exact at the return.

Now suppose that $v\notin\Desc(\Pini)$.
By Lemma~\ref{lem:fp}(c), $v$ is settled; it is complete from the return of \FP{} on.
If $v\in S$, line~\ref{bm:back} inserts $\langle v,\delta(v)\rangle$.
So $v\notin S$, and since $v\in\Desc(S)=\Desc(\Sc)$ below $B$, it has a parent in $\Desc(S)$.
Let $w$ be a parent of $v$ in $\Desc(S)$.
If $\delta(w)\ge B'$, then $w$ is not a counterexample, and an ancestor of $w$ is exact in $\D$ at the return, which is excluded.
So $w\in\DescB{B'}{S}=U^{(q)}\cup W'$, and $w\notin U^{(q)}$ because $v\notin\Desc(\Pini)$.
Hence all parents of $v$ in $\Desc(S)$ lie in $W'$, and the other parents were complete at the call by (R2).
Line~\ref{bm:wrelax} calls $\Relax(\es(v))$ on behalf of a parent in $W'$, at a time when all parents are complete.
By (D3) it returns $\delta(v)\in[B',B)$, and line~\ref{bm:winsert} inserts the pair.
So $v$ is exact in $\D$ at the return, a contradiction.

\emph{Sizes.}
Assume $|S|\le\sigma_l$.
A pull returns at most $M_l$ vertices, and line~\ref{bm:pick} adds fewer than $3k$ vertices for each of them, by Lemma~\ref{lem:fp}(a).
So $|S_i|\le3kM_l=6kt\,2^{(l-1)t}\le\sigma_{l-1}$ by~\eqref{eq:par}.
Before the last iteration $|U|<\theta_l$; the last iteration adds $|U_q|\le3\theta_{l-1}\le\theta_l$ vertices by induction, and $|W'|\le|W|\le(k-1)|S|\le\theta_l$ by Lemma~\ref{lem:fp}(b).
For $l=0$, $|U|\le\theta_0$.
\end{proof}

\begin{theorem}\label{thm:correct}
For a hypergraph in normal form, $\BM(L,\infty,\{s\})$ terminates with $\hk[v]=\ds(v)$ for every vertex $v$.
\end{theorem}

\begin{proof}
(R1) and (R2) hold, because $s$ is complete and $\Desc(\{s\})=V_{\mathrm{fin}}$.
By Lemma~\ref{lem:bmssp}(e), a non-empty returned structure would give $|U|\ge\theta_L\ge t^{3}n>n$.
So $B'=\infty$ and $U=V_{\mathrm{fin}}$ is complete, and a vertex outside $V_{\mathrm{fin}}$ keeps the label $\infty$.
\end{proof}

\section{Running time}\label{sec:time}

The time is counted in three parts.
Work that is proportional to the size of a returned set is charged to its vertices, and a vertex is returned at most once on each level of the recursion (Lemma~\ref{lem:tree}).
An insertion into $\D$ that follows a relaxation is charged to an incidence, and an incidence pays for at most one such insertion in the whole execution (Lemma~\ref{lem:once}).
The other expensive steps are the exhausted searches and the selection of new pivots; Lemmas~\ref{lem:q} and~\ref{lem:resel} bound their number.

Consider the recursion tree $\mathcal{T}$ of $\BM(L,\infty,\{s\})$.
For a node $x$ let $l_x$, $B_x$, $S_x$ be its arguments and $(B'_x,U_x,\D_x)$ its result.
If $l_x\ge1$, let $p_x$, $Q_x$, $W_x$, $W'_x$ refer to the call at $x$.
All nodes satisfy $|S_x|\le\sigma_{l_x}$, by Lemma~\ref{lem:bmssp}.

\begin{lemma}\label{lem:tree}
\begin{enumerate}[label=\textup{(\alph*)},nosep]
\item If $y$ is a child of $x$, then $U_y\subseteq U_x$ and $B_y\le B_x$, and the sets $U_y$ of the children of $x$ are disjoint.
Hence nodes of the same depth have disjoint sets $U$, the nodes $x$ with $u\in U_x$ form a path that starts at the root, and $\sum_{x\in\mathcal{T}}|U_x|\le(L+1)n$.
\item If $x$ is full, then $S_x\subseteq U_x$. If $x$ is partial, then $|S_x|\le|U_x|/t$.
\item If $l_x\ge1$, then $p_x\le2|U_x|/k$.
\item Every vertex that ever has a pair in $\D_x$ belongs to $S_x$ or is the head of a hyperedge of $\out(u)$ for some $u\in U_x$.
The number $N_x$ of pairs that are ever added to $\D_x$ is at most $10|U_x|$.
If $l_x\ge1$, the requirements of Lemma~\ref{lem:ds} on $\D_x$ and on the merged structures hold, and an insertion into $\D_x$ takes amortized time $O(t)$.
If $l_x=0$, an operation on $\D_x$ takes time $O(\log t)$.
\end{enumerate}
\end{lemma}

\begin{proof}
(a) The first two statements hold by construction, and the third is Lemma~\ref{lem:bmssp}(g).
Two nodes of the same depth lie below two different children of their lowest common ancestor, so their sets are disjoint.
Hence a vertex $u$ lies in $U_x$ for at most one node $x$ of each depth, and with $x$ for the parent of $x$; these nodes form a path that starts at the root.
Finally, $\mathcal{T}$ has depth $L$.

(b) Let $v\in S_x$.
Then $v\in\Desc(S_x)$ and $\delta(v)\le\hd[v]<B_x$, so $v\in\DescB{B_x}{S_x}$.
If the call is full, $U_x=\DescB{B_x}{S_x}$ by Lemma~\ref{lem:bmssp}(a) and (e).
If it is partial, $|U_x|\ge\theta_{l_x}=t\,\sigma_{l_x}\ge t|S_x|$.

(c) If the call is full, $T\subseteq\DescB{B_x}{S_x}=U_x$, and $p_x<|T|/(k-1)\le2|U_x|/k$ by Lemma~\ref{lem:fp}(b).
If it is partial, $p_x<3|S_x|\le3|U_x|/t\le|U_x|/(2k)$ by (b) and~\eqref{eq:par}.

(d) The first statement holds for the pairs that are inserted at $x$, by inspection of the two algorithms.
A merged pair comes from a child $y$; its vertex is the head of a hyperedge that leaves a vertex of $U_y\subseteq U_x$, or it is in $S_y$, by induction.
A vertex of $S_y$ is a member, hence in $S_x$, or it was pulled from $\D_x$, and then the statement holds for it because it had a pair in $\D_x$ before.
So a returned structure $\D_y$ has at most $|S_y|+2|U_y|\le3|U_y|$ pairs, by (b).
At a node with $l_x\ge1$, pairs are added as follows: at most $|S_x|$ in line~\ref{bm:init}; at most $3|U_x|$ by merging; at most $2|U_x|$ in line~\ref{bm:insert}; at most $|S_x|$ in line~\ref{bm:resel}, because each selection follows the removal of a vertex of $S_x$ from its group; at most $|S_x|$ in line~\ref{bm:back}; and at most $2|U_x|$ in line~\ref{bm:winsert}.
With (b) this gives $N_x\le10|U_x|\le30\,\theta_{l_x}$.
Then $N_x/M_{l_x}\le15\,t^{2}2^{t}$, so $\log(N_x/M_{l_x})\le t+2\log t+4\le2t\le M_{l_x}$ by~\eqref{eq:par}.
For the merges, $M_{l-1}<M_l/3$ for $l\ge2$, and $1<M_1/3$.
At a base node $N_x\le|S_x|+2|U_x|+1\le3t^{3}+1$.
\end{proof}

The next lemma takes the place of Observation~3.5 of~\cite{DMSY26}.
An \emph{insertion event} is an insertion in line~\ref{bm:insert} or line~\ref{bm:winsert} of Algorithm~\ref{alg:bmssp} or in line~\ref{bc:insert} of Algorithm~\ref{alg:base}.
It follows an accepted call $\Relax(e)$ on behalf of some $u$; we say that it \emph{belongs to} the incidence $(e,u)$ and that its \emph{head} is $\head(e)$.

\begin{lemma}\label{lem:once}
At most one insertion event belongs to each incidence.
Hence there are at most $2n$ insertion events, and at most $\mathrm{in}(v)$ of them have head $v$, where $\mathrm{in}(v)$ is the number of incidences $(e,u)$ with $\head(e)=v$.
\end{lemma}

\begin{proof}
Fix $(e,u)$, and let $y_0,y_1,\dots,y_r$ be the path from the deepest node $y_0$ with $u\in U_{y_0}$ to the root (Lemma~\ref{lem:tree}(a)).
Calls of $\Relax(e)$ on behalf of $u$ that can be followed by an insertion event are made once at each of these nodes, in this order in time.
At $y_0$ the call is made in \BC{} if $l_{y_0}=0$, and in line~\ref{bm:wrelax} otherwise, since $u\in W'_{y_0}$.
At $y_j$ with $j\ge1$ it is made in line~\ref{bm:relax}, in the iteration whose recursive call is $y_{j-1}$.
Let $\beta_j$ be the key that $\Relax(e)$ computes at $y_j$, whether the call is accepted or not.
Labels never increase, so $\beta_0\ge\beta_1\ge\dots\ge\beta_r$.
An insertion event at $y_j$ requires $\beta_j<B_{y_j}$, and for $j\ge1$ also $\beta_j\ge B_{y_{j-1}}$.
If there are insertion events at $y_j$ and at $y_{j'}$ with $j<j'$, then $\beta_{j'}\le\beta_j<B_{y_j}\le B_{y_{j'-1}}\le\beta_{j'}$, a contradiction.
\end{proof}

In a graph the value of an edge that leaves a complete vertex is fixed, and the corresponding statement in~\cite{DMSY26} uses this.
Here the value of $e$ can still change while another tail of $e$ is incomplete.
The proof only needs that it does not increase.

The next two lemmas restate the two amortization arguments of~\cite[Section~3.6]{DMSY26}.

\begin{lemma}\label{lem:q}
$\sum|Q_x|\le3n$, where the sum runs over the full nodes $x$ with $l_x\ge1$.
\end{lemma}

\begin{proof}
We first show the following.
\emph{Let $v\in Q_x$, and let $z\ne x$ be a node of the subtree of $x$ with $v\in S_z$. Then an insertion event with head $v$ occurs after the call at $x$ begins and before the call at $z$ begins.}
It suffices to prove this for the node $z$ that is called first among these nodes; let $y$ be its parent.
A vertex of $S_z$ was pulled from $\D_y$ or was added in line~\ref{bm:pick}.
In the second case $v\in S_y\setminus Q_y$; then $y\ne x$, so $y$ is a node of the subtree other than $x$ with $v\in S_y$ that is called before $z$, which contradicts the choice of $z$.
So the pair of $v$ was pulled from $\D_y$.
A pair in a structure is created by an insertion of a vertex of the set $S$ of that call, or by an insertion event, or it is taken over from the structure of a child, or it is put back by \BC.
Follow the pair of $v$ back to its creation, at a node $y'$ of the subtree of $y$.
If it was created by an insertion of a vertex of $S_{y'}$, then $v\in S_{y'}$.
If $y'\ne x$, this contradicts the choice of $z$, because $y'$ is called before $z$.
If $y'=x$, the insertion was made in line~\ref{bm:init} or~\ref{bm:resel}, because line~\ref{bm:back} is executed after all children; but these lines insert members, and $v\in Q_x$ is not a member.
So the pair was created by an insertion event with head $v$, at a node of the subtree of $x$ and before $z$ is called.

Now fix a vertex $v$.
If $x$ is full and $v\in Q_x$, then $v\in S_x\subseteq U_x$ by Lemma~\ref{lem:tree}(b).
So these nodes lie on a path from the root; let $x_1,\dots,x_r$ be them, from top to bottom.
For $2\le m\le r$ there is an insertion event with head $v$ after the call at $x_{m-1}$ begins and before the call at $x_m$ begins.
These time intervals are disjoint, so the events are different, and $r-1\le\mathrm{in}(v)$ by Lemma~\ref{lem:once}.
Summing over $v$ gives at most $n+2n$.
\end{proof}

\begin{lemma}\label{lem:resel}
Let $R_x$ be the number of pivots that are removed in line~\ref{bm:remove} at a node $x$ with $l_x\ge1$; it bounds the number of selections in line~\ref{bm:resel}.
If $x$ is partial, $R_x\le|U_x|/t$.
Moreover $\sum(R_x-p_x)\le2n$, where the sum runs over the full nodes with $l_x\ge1$.
\end{lemma}

\begin{proof}
A removed pivot is a vertex of $S_x$, and it is removed once, so $R_x\le|S_x|$; for a partial node use Lemma~\ref{lem:tree}(b).

Let $x$ be full.
Then $T\subseteq U_x$, so by Lemma~\ref{lem:fp}(a) all vertices of the trees $F_j$ lie in $U_x$, which is the disjoint union of the sets $U_i$ and of $W'$.
Call these sets the \emph{classes}, and call an edge of a tree $F_j$ \emph{split} if its end vertices lie in different classes.
Let $g_j$ be the number of pivots of group $j$ that are removed.
They are removed in different iterations, so they are $g_j$ vertices of $F_j$ in different classes, and $F_j$ has at least $g_j-1$ split edges.
The trees $F_j$ share no edges, so $R_x-p_x\le\sum_j\max\{g_j-1,0\}$ is at most the number of split edges at $x$.

An edge of a tree $F_j$ joins a tail $a$ of some hyperedge to its head $b$, by (S2) in the proof of Lemma~\ref{lem:fp}.
There are at most $2n$ such pairs $\{a,b\}$.
A pair can be a split edge at one full node only.
Indeed, the nodes whose set $U$ contains both $a$ and $b$ form a path from the root by Lemma~\ref{lem:tree}(a), and if the edge is split at $x$, then no child of $x$ has both in its set, so $x$ is the last node of this path.
\end{proof}

\begin{theorem}\label{thm:time}
For a hypergraph in normal form with $n$ vertices, and with $t=\max\{2^{7},\lceil\sqrt{\log n\,\log\log n}\,\rceil\}$, the call $\BM(L,\infty,\{s\})$ runs in time $O\bigl(n\sqrt{\log n\,\log\log n}\bigr)$.
\end{theorem}

\begin{proof}
We bound the work at each node $x$ without its recursive calls; write $U=U_x$, $S=S_x$ and so on.

At a base node there are $|S|$ initial insertions, at most $|U|+1$ pulls and at most $2|U|$ relaxations, each with at most one insertion.
By Lemma~\ref{lem:tree}(b) and (d) this is time $O(|U|\log t)$.

Let $l_x\ge1$.
We go through Algorithm~\ref{alg:bmssp}.
\begin{enumerate}[label=\textup{(\arabic*)},leftmargin=*,itemsep=1pt,topsep=2pt]
\item \FP{} takes time $O((p+|Q|)k\log k)=O(|U|\log t+t|Q|)$, by Lemma~\ref{lem:fp}(e), Lemma~\ref{lem:tree}(c) and~\eqref{eq:par}.
\item Line~\ref{bm:init} makes at most $p$ insertions, in time $O(pt)=O(|U|\,t/k)=O(|U|\log t)$.
\item All pulls and merges together take time $O(N_x)=O(|U|)$, and so does the filter in line~\ref{bm:filter}, with a mark on the vertices of $U$.
\item Line~\ref{bm:pick} takes time $O(k)$ for each pulled pivot.
If the recursive call of the iteration is partial, there are at most $|S_i|\le|U_i|/t$ of them.
If it is full, every pulled pivot lies in $S_i\subseteq U_i$ and is removed in line~\ref{bm:remove}.
So line~\ref{bm:pick} takes time $O(|U|+kR_x)$ in total.
\item Line~\ref{bm:remove} takes time $O(|U_i|)$, and the loop in line~\ref{bm:relax} makes at most $2|U_i|$ relaxations.
\item A selection in line~\ref{bm:resel} takes time $O(k+t)=O(t)$, and there are at most $R_x$ of them.
\item Line~\ref{bm:back} scans $S$, and it inserts only if the call is partial; this is time $O(|S|+t|S|)=O(|U|)$ then, and $O(|U|)$ otherwise.
\item Lines~\ref{bm:wprime} and~\ref{bm:wrelax} scan $W$, with $|W|\le k|Q|$, and make at most $2|U|$ relaxations.
The vertices of $U$ are marked in an array before the scan, so that the returned set has no duplicates.
\item Every insertion event at $x$ takes time $O(t)$; let $I_x$ be their number.
\end{enumerate}
For the bookkeeping, a call stores the index of the group of every vertex of $S\setminus Q$, and a mark for every vertex of $U$.
A vertex of $S_i$ can be put into a group again by the recursive call, and the caller needs its own index of this vertex after the call has returned, in lines~\ref{bm:remove} and~\ref{bm:update}.
The indices and the marks are therefore kept in one array for each level $0,\dots,L$.
This is enough, because a call at level $l$ makes its recursive calls one after the other and at level $l-1$, so at most one call per level is active at any time.
The arrays are set up once, in time $O(nL)$, and a call clears its entries before it returns.
The marks for the trees of $\Fbar$ are used only inside \FP{}, which makes no recursive call, so one array suffices for them, and clearing it is covered by item~(1).
Setting and clearing the entries of a call, and the scans for the minima in line~\ref{bm:init}, take time $O(|S|+|U|)$.
In total the work at $x$ is
\[
O\bigl(|U_x|\log t\bigr)+O(t)\cdot\bigl(|Q_x|+R_x+I_x\bigr).
\]
We sum over $\mathcal{T}$.
By Lemma~\ref{lem:tree}(a), $\sum_x|U_x|\le(L+1)n$.
By Lemma~\ref{lem:q} and Lemma~\ref{lem:tree}(b), $\sum_x|Q_x|\le3n+(L+1)n/t$.
By Lemma~\ref{lem:resel} and Lemma~\ref{lem:tree}(c), $\sum_xR_x\le2n+2(L+1)n/k+(L+1)n/t$.
By Lemma~\ref{lem:once}, $\sum_xI_x\le2n$.
Since $t/k\le\log t$, the total time, including $O(nL)$ for the arrays, is
\[
O\bigl(nL\log t+nt\bigr)=O\Bigl(n\Bigl(\frac{\log n\,\log t}{t}+t\Bigr)\Bigr).
\]
For $n$ large enough, $t=\lceil\sqrt{\log n\log\log n}\,\rceil\le\log n$, so $\log t\le\log\log n$ and both terms are $O(\sqrt{\log n\log\log n})$.
For smaller $n$ the value $t=2^{7}$ gives time $O(n\log n)$ with $\log n$ bounded by a constant.
\end{proof}

\begin{proof}[Proof of Theorem~\ref{thm:main}]
By the assumption of Section~\ref{sec:defs}, $n\le\norm{H}+1$.
Apply Lemma~\ref{lem:normal}, and then Theorems~\ref{thm:correct} and~\ref{thm:time} to the normal form, which has $O(\norm{H})$ vertices.
If the normal form has fewer than four vertices, Knuth's algorithm is used instead.
\end{proof}

\section{A sanity check by simulation}\label{sec:sim}

The results of this paper rest on the proofs of Sections~\ref{sec:correct} and~\ref{sec:time}, and this section is not part of the argument.
Since the proofs are long, we also tested their statements on random instances.
We implemented Algorithms~\ref{alg:fp}--\ref{alg:bmssp} as they are written, with a binary heap in place of the structure of Lemma~\ref{lem:ds}.
The simulation therefore says nothing about running time.
The reference is Knuth's algorithm on extended costs.

Each instance is run twice.
The first run records the hyperedges $\es$ and thus the dependency DAG.
The second run checks the statements of the proofs against this DAG.
At every call it checks requirements (R1) and (R2).
For \FP{} it checks parts (a)--(d) of Lemma~\ref{lem:fp}, statement $(\star)$, and that no accepted call has a head that was extracted earlier in the same search.
In the main loop it checks (I1)--(I4), $b_i>b_{i-1}$ and the precondition of \textsc{Merge}, after every iteration and after the initialization.
At every return it checks conditions (a)--(e) of Lemma~\ref{lem:bmssp}.
Over the whole run it checks Lemma~\ref{lem:once}, the bound $r-1\le\mathrm{in}(v)$ in the proof of Lemma~\ref{lem:q}, and the bound on $g_j$ in the proof of Lemma~\ref{lem:resel}.
The parameters are small and are chosen independently of each other, $k\in\{2,\dots,5\}$, $t\in\{1,2,3\}$, $M_l=\mu2^{(l-1)t}$ and $\theta_l=\vartheta2^{lt}$ with $\mu\le8$ and $\vartheta\le20$, so that partial calls are frequent.
These values do not satisfy~\eqref{eq:par}.
With $t\ge2^{7}$ no call above level~$0$ would be partial on instances of any size that can be run, since $\theta_1>2^{128}$.
The simulation therefore tests the logic of the proofs, that is, the invariants and the counting arguments, and it does not test the size bounds that depend on~\eqref{eq:par}.
Instances come from five families: random hypergraphs, ordinary graphs, chains, grids and layered instances, with hyperedges of the form $v\leftarrow(u,u)$ added.

\begin{table}[t]
\centering
\caption{Simulation of the algorithm. ``Wrong'' counts instances with a wrong output, ``Viol.'' counts failed checks. NF: after the reduction of Lemma~\ref{lem:normal}. The checks of the proofs were not made on the $20$ largest instances (--), so the total in the last column refers to the other $12{,}660$ instances.}
\label{tab:sim}
\small\setlength{\tabcolsep}{4pt}
\begin{tabular}{@{}p{0.47\columnwidth}rrrr@{}}
\toprule
Instances & Number & Calls & Wrong & Viol.\\
\midrule
Weights $0$--$2$, $8$--$50$ vertices & 4800 & 61\,487 & 0 & 0\\
Weights $0$--$3$, $200$--$1500$ vertices & 180 & 29\,927 & 0 & 0\\
Weights up to $2^{40}$, $8$--$50$ vertices & 2400 & 30\,687 & 0 & 0\\
NF, weights $0$--$2$, small & 1800 & 100\,756 & 0 & 0\\
NF, weights $0$--$3$, medium & 180 & 216\,145 & 0 & 0\\
Weights $0$--$3$, $20\,000$ and $60\,000$ vertices & 20 & 114\,756 & 0 & --\\
\midrule
Without line~\ref{bm:update}, small & 3300 & 81\,945 & 0 & 0\\
\midrule
All & 12\,680 & 635\,703 & 0 & 0\\
\bottomrule
\end{tabular}
\end{table}

Table~\ref{tab:sim} shows the results.
No output was wrong and no check failed.
About half of the $635{,}703$ calls were partial, so the rule for $B'$ and the returned structures were exercised.
In the first two rows, $4385$ of the $4980$ instances have two vertices with the same optimal pair of cost and size, so the tie-breaking rules were exercised.
For the instances in normal form, the costs were also compared with those of the original instance.
For the $20$ largest instances only the outputs were checked, so the invariants were tested only on the smaller instances of Table~\ref{tab:sim}.
In the first six rows, $54{,}903$ pulled pairs were stale and were dropped by the filter, $381$ executions of the loop body were void, $166{,}438$ members were fetched through their pivot, and $59{,}603$ pivots were selected again.
The second half of (I4) was tested on $4133$ complete members without an exact ancestor.
Line~\ref{bm:update} was executed only $64$ times, and the variant without it passed the same checks (Remark~\ref{rem:diff}).

\paragraph{Controls}
We removed one step at a time, on $2400$ instances with small weights each.
Without the filter in line~\ref{bm:filter}, a vertex was returned twice by the recursive calls of one node $12{,}227$ times, $10{,}871$ incidences caused more than one insertion, and the bound in the proof of Lemma~\ref{lem:q} failed four times.
Without line~\ref{bm:pick}, the bounds $B'_i$ failed to increase $214$ times, and $1070$ incidences caused more than one insertion.
In both controls all outputs were still correct.
So these two steps matter for the invariants and for the counting, and a wrong output is not a sensitive test for them.

\section{Conclusion}\label{sec:concl}

The method of Duan et al.\ does not need paths.
It works for additive hyperpaths once the shortest-path tree is replaced by the dependency DAG and each vertex is followed through its last parent.
To our knowledge this gives the first improvement over Knuth's algorithm for the additive grammar problem on sparse instances.
The first algorithm of this kind~\cite{DMMSY25} can be treated in the same way; it gives the weaker bound $O(\norm{H}\log^{2/3}\norm{H})$, and we omit it.

The result rests on some assumptions.
The model charges unit cost for arithmetic on costs and on size counters, which can be numbers with $\Theta(n)$ bits (Remark~\ref{rem:model}).
Knuth's algorithm needs no counters, so in this respect the comparison with it favours our algorithm.
The data structure and the tree partition of~\cite{DMSY26} are used as black boxes.
The bound is better than Knuth's only for $\norm{H}=o\bigl(n\sqrt{\log n/\log\log n}\bigr)$, and by a factor of at most $\sqrt{\log n/\log\log n}$, so the result is theoretical.
The simulation of Section~\ref{sec:sim} is a sanity check and not evidence for the running time, and it uses small parameters that do not satisfy~\eqref{eq:par}.

Several questions remain open.
\begin{itemize}[nosep]
\item Can ties be broken with auxiliary values of $O(\log n)$ bits?
\item The bound of~\cite{DMSY26} for graphs is $O(m\sqrt{\log n}+\sqrt{mn\log n\log\log n})$, which is smaller than ours when $m$ is much larger than $n$.
It is obtained by reducing the degrees only to a parameter and balancing this parameter against $t$.
Our normal form reduces all degrees to two, and it replaces a hyperedge with many tails by a chain of new vertices.
One obstacle is the cost of a relaxation.
For a hyperedge with $r$ tails it reads $r$ labels, and the algorithm relaxes the hyperedge at least once on behalf of each tail, so of the order of $r^{2}$ labels are read.
The chain avoids this, but it adds a vertex for each tail, so the normal form has $\Theta(\norm{H})$ vertices whatever $n$ is.
Is there a bound of this form for hypergraphs, in terms of the number of vertices and the total size separately?
\item What about other superior functions, in particular the maximum in place of the sum?
Lemma~\ref{lem:labels}(b) uses strict monotonicity, which fails for the maximum.
\item The proof does not use line~\ref{bm:update} of Algorithm~\ref{alg:bmssp}.
Is there an input family on which this line changes the running time?
\end{itemize}

\section*{Use of generative AI}
A generative AI assistant (Claude, Anthropic) helped to draft this paper and to check the correctness of its proofs.
The authors verified the proofs and take full responsibility for the content.

\bibliographystyle{elsarticle-num}
\bibliography{refs}

\begin{thebibliography}{10}
\expandafter\ifx\csname url\endcsname\relax
  \def\url#1{\texttt{#1}}\fi
\expandafter\ifx\csname urlprefix\endcsname\relax\def\urlprefix{URL }\fi
\expandafter\ifx\csname href\endcsname\relax
  \def\href#1#2{#2} \def\path#1{#1}\fi

\bibitem{Knuth77}
D.~E. Knuth, A generalization of {D}ijkstra's algorithm, Information Processing
  Letters 6~(1) (1977) 1--5.
\newblock \href {https://doi.org/10.1016/0020-0190(77)90002-3}
  {\path{doi:10.1016/0020-0190(77)90002-3}}.

\bibitem{Nederhof03}
M.-J. Nederhof, Weighted deductive parsing and {K}nuth's algorithm,
  Computational Linguistics 29~(1) (2003) 135--143.
\newblock \href {https://doi.org/10.1162/089120103321337467}
  {\path{doi:10.1162/089120103321337467}}.

\bibitem{KM04}
D.~Klein, C.~D. Manning, Parsing and hypergraphs, in: New Developments in
  Parsing Technology, Vol.~23 of Text, Speech and Language Technology,
  Springer, 2004, pp. 351--372.
\newblock \href {https://doi.org/10.1007/1-4020-2295-6_18}
  {\path{doi:10.1007/1-4020-2295-6_18}}.

\bibitem{Huang08}
L.~Huang, \href{https://aclanthology.org/C08-5001/}{Advanced dynamic
  programming in semiring and hypergraph frameworks}, in: Coling 2008: Advanced
  Dynamic Programming in Computational Linguistics: Theory, Algorithms and
  Applications -- Tutorial notes, Manchester, UK, 2008, pp. 1--18.
\newline\urlprefix\url{https://aclanthology.org/C08-5001/}

\bibitem{RMS21}
Y.~Ramusat, S.~Maniu, P.~Senellart, A practical dynamic programming approach to
  {D}atalog provenance computation, arXiv:2112.01132 (2021).

\bibitem{SYL26}
B.~Sun, J.~Ye, H.~Li, Not all e-graph cycles are equal: Identifying removable
  cycles for extraction, arXiv:2612.04180 (2026).

\bibitem{GLPN93}
G.~Gallo, G.~Longo, S.~Pallottino, S.~Nguyen, Directed hypergraphs and
  applications, Discrete Applied Mathematics 42~(2--3) (1993) 177--201.
\newblock \href {https://doi.org/10.1016/0166-218X(93)90045-P}
  {\path{doi:10.1016/0166-218X(93)90045-P}}.

\bibitem{AL17}
G.~Ausiello, L.~Laura, Directed hypergraphs: Introduction and fundamental
  algorithms---a survey, Theoretical Computer Science 658 (2017) 293--306.
\newblock \href {https://doi.org/10.1016/j.tcs.2016.03.016}
  {\path{doi:10.1016/j.tcs.2016.03.016}}.

\bibitem{Dijkstra59}
E.~W. Dijkstra, A note on two problems in connexion with graphs, Numerische
  Mathematik 1 (1959) 269--271.
\newblock \href {https://doi.org/10.1007/BF01386390}
  {\path{doi:10.1007/BF01386390}}.

\bibitem{FT87}
M.~L. Fredman, R.~E. Tarjan, Fibonacci heaps and their uses in improved network
  optimization algorithms, Journal of the ACM 34~(3) (1987) 596--615.
\newblock \href {https://doi.org/10.1145/28869.28874}
  {\path{doi:10.1145/28869.28874}}.

\bibitem{DMMSY25}
R.~Duan, J.~Mao, X.~Mao, X.~Shu, L.~Yin, Breaking the sorting barrier for
  directed single-source shortest paths, in: Proceedings of the 57th Annual ACM
  Symposium on Theory of Computing (STOC 2025), ACM, 2025, pp. 36--44, full
  version: arXiv:2504.17033.
\newblock \href {https://doi.org/10.1145/3717823.3718179}
  {\path{doi:10.1145/3717823.3718179}}.

\bibitem{DMMSY26J}
R.~Duan, J.~Mao, X.~Mao, X.~Shu, L.~Yin, Breaking the sorting barrier for
  directed single-source shortest paths, Journal of the ACM 73~(6) (2026).
\newblock \href {https://doi.org/10.1145/3849867} {\path{doi:10.1145/3849867}}.

\bibitem{DMSY26}
R.~Duan, X.~Mao, X.~Shu, L.~Yin, A faster directed single-source shortest path
  algorithm, in: 53rd International Colloquium on Automata, Languages, and
  Programming (ICALP 2026), Vol. 374 of LIPIcs, Schloss Dagstuhl --
  Leibniz-Zentrum f{\"u}r Informatik, 2026, pp. 81:1--81:23, full version:
  arXiv:2602.07868.
\newblock \href {https://doi.org/10.4230/LIPIcs.ICALP.2026.81}
  {\path{doi:10.4230/LIPIcs.ICALP.2026.81}}.

\bibitem{HHRTT24}
B.~Haeupler, R.~Hlad{\'\i}k, V.~Rozho{\v n}, R.~E. Tarjan, J.~T{\v e}tek,
  Universal optimality of {D}ijkstra via beyond-worst-case heaps, in: 2024 IEEE
  65th Annual Symposium on Foundations of Computer Science (FOCS), 2024, pp.
  2099--2130.
\newblock \href {https://doi.org/10.1109/FOCS61266.2024.00125}
  {\path{doi:10.1109/FOCS61266.2024.00125}}.

\bibitem{Thorup99}
M.~Thorup, Undirected single-source shortest paths with positive integer
  weights in linear time, Journal of the ACM 46~(3) (1999) 362--394.
\newblock \href {https://doi.org/10.1145/316542.316548}
  {\path{doi:10.1145/316542.316548}}.

\bibitem{PR05}
S.~Pettie, V.~Ramachandran, A shortest path algorithm for real-weighted
  undirected graphs, SIAM Journal on Computing 34~(6) (2005) 1398--1431.
\newblock \href {https://doi.org/10.1137/S0097539702419650}
  {\path{doi:10.1137/S0097539702419650}}.

\bibitem{DMSY23}
R.~Duan, J.~Mao, X.~Shu, L.~Yin, A randomized algorithm for single-source
  shortest path on undirected real-weighted graphs, in: 2023 IEEE 64th Annual
  Symposium on Foundations of Computer Science (FOCS), 2023, pp. 484--492.
\newblock \href {https://doi.org/10.1109/FOCS57990.2023.00035}
  {\path{doi:10.1109/FOCS57990.2023.00035}}.

\bibitem{GZ26}
V.~Grishin, A.~L. Zabokritskiy, Improved bounds for directed {SSSP} in sparse
  and intermediate-density graphs, arXiv:2611.26453 (2026).

\bibitem{HS26}
J.~Y.-C. Hu, Z.~Song, Fixed-depth bootstrapping for directed shortest paths,
  arXiv:2611.36521 (2026).

\bibitem{Cai26}
B.~Cai, Uniform guarded bootstrapping for topology-sensitive directed shortest
  paths, arXiv:2611.34600 (2026).

\bibitem{KR26}
A.~Kadria, L.~Roditty, A faster undirected single-source shortest path
  algorithm, arXiv:2609.15247 (2026).

\bibitem{CCF25}
L.~Castro, T.~Clementino, R.~de~Freitas, Implementation and brief experimental
  analysis of the {D}uan et al.\ (2025) algorithm for single-source shortest
  paths, arXiv:2511.03007 (2025).

\bibitem{DG84}
W.~F. Dowling, J.~H. Gallier, Linear-time algorithms for testing the
  satisfiability of propositional {H}orn formulae, The Journal of Logic
  Programming 1~(3) (1984) 267--284.
\newblock \href {https://doi.org/10.1016/0743-1066(84)90014-1}
  {\path{doi:10.1016/0743-1066(84)90014-1}}.

\bibitem{RR96}
G.~Ramalingam, T.~Reps, An incremental algorithm for a generalization of the
  shortest-path problem, Journal of Algorithms 21~(2) (1996) 267--305.
\newblock \href {https://doi.org/10.1006/jagm.1996.0046}
  {\path{doi:10.1006/jagm.1996.0046}}.

\bibitem{NAP05}
L.~R. Nielsen, K.~A. Andersen, D.~Pretolani, Finding the {$K$} shortest
  hyperpaths, Computers \& Operations Research 32~(6) (2005) 1477--1497.
\newblock \href {https://doi.org/10.1016/j.cor.2003.11.014}
  {\path{doi:10.1016/j.cor.2003.11.014}}.

\bibitem{FM07}
P.~F. Felzenszwalb, D.~McAllester, The generalized {A*} architecture, Journal
  of Artificial Intelligence Research 29 (2007) 153--190.
\newblock \href {https://doi.org/10.1613/jair.2187}
  {\path{doi:10.1613/jair.2187}}.

\bibitem{Frederickson85}
G.~N. Frederickson, Data structures for on-line updating of minimum spanning
  trees, with applications, SIAM Journal on Computing 14~(4) (1985) 781--798.
\newblock \href {https://doi.org/10.1137/0214055} {\path{doi:10.1137/0214055}}.

\end{thebibliography}

\end{document}